\documentclass[11pt, a4paper]{article}

\usepackage[margin=1in]{geometry}
\usepackage{amsmath, amssymb, amsthm}
\usepackage{graphicx}
\usepackage{bbm}
\usepackage{hyperref}
\usepackage{cleveref}
\usepackage{mathtools}

\hypersetup{
    colorlinks=true,
    linkcolor=blue,
    filecolor=magenta,      
    urlcolor=cyan,
}

\newtheorem{theorem}{Theorem}[section]
\newtheorem{proposition}[theorem]{Proposition}
\newtheorem{lemma}[theorem]{Lemma}
\newtheorem{corollary}[theorem]{Corollary}
\theoremstyle{definition}

\theoremstyle{remark}
\newtheorem{remark}[theorem]{Remark}

\numberwithin{equation}{section}
\numberwithin{theorem}{section}

\title{\bf Large-$N$ expansion of the correlations for the circular Jacobi ensemble about its singular point}
\author{}
\date{}

\author{Peter J. Forrester${}^1$ and 
Bo-Jian Shen${}^1$}
\date{}

\begin{document}

\maketitle

${}^1$School of Mathematics and Statistics,  The University of Melbourne,
Victoria 3010, Australia. \: \: Email: {\tt pjforr@unimelb.edu.au};  {\tt bojian.shen@unimelb.edu.au}\\


\bigskip

\

\begin{abstract}
The circular Jacobi ensemble of unitary matrices
modifies the eigenvalue probability density of the circular $\beta$ ensemble by the inclusion of  factors
$\prod_{l=1}^N e^{-q(\theta_l - \pi)} | 1 - e^{i \theta_l} |^{\beta p}$. Our interest is in the scaled large $N$ expansion
 of the correlation functions in the neighbourhood of $\theta =0$, $\theta_l = c X_l/M$ for some fixed $c>0$ and $M = N+p$.
 For $\beta =1$ as well as for all even $\beta$ we are able to show that the correlations have an asymptotic expansion in powers of $M^{-2}$, which moreover for $\beta p\in\mathbb Z_{\geq 0}$ is a convergent series for $\{X_l\}$ fixed. In the even $\beta$ case, this relies on known Jack polynomial based hypergeometric function expressions. Specialising to the one-point function, the latter permit a $\beta$-dimensional integral form, which in turn allows for the derivation of an explicit differential relation expressing the first correction in terms of the limiting functional form. It is noted that in the scaled limit $q \to \infty$ this implies the corresponding result in the case of the Laguerre $\beta$ ensemble density expanded about the hard edge. Using an hypothesis put forward recently by Bornemann, the differential operator can be used to formulate an analogous relationship between the limiting scaled gap probability generating function at the singularity and its leading correction. In the cases $\beta =1,2$ and 4 particular bases 
 of dimension three ($\beta = 2$) and five ($\beta =1,4$) involving confluent hypergeometric functions are identified, in terms of which the density and its corrections can be expressed via linear combinations.
\end{abstract}

\section{Introduction}
\subsection{Edge scalings of the classical ensembles}
Let $w(x)$ denote one of the four real valued weight functions from the theory of orthogonal polynomials
\begin{equation}\label{1.0}
    w(x) = \begin{cases} e^{-\beta x^2/2}, & {\rm Gaussian} \\
    x^a e^{- \beta x/2} \mathbbm 1_{x >0}, & {\rm Laguerre} \\
    x^a ( 1 - x)^b  \mathbbm 1_{1>x >0}, & {\rm Jacobi} \\
    (1 - i x)^{\eta} (1 + i x)^{\bar{\eta}}, & {\rm Cauchy}
    \end{cases}
\end{equation}
(here the scale factors involving the parameter $\beta > 0$ in the first two are for later convenience).
With  $w(x)$ one of the classical weights (\ref{1.0}),
we use the terminology classical $\beta$ ensemble for random matrices with a real spectrum and joint eigenvalue probability density function (PDF) proportional to
\begin{equation}\label{1.1}
\prod_{l=1}^N w(x_l) \prod_{1 \le j < k \le N}
|x_k - x_j|^\beta.
\end{equation}
As it appears in this expression, the parameter $\beta > 0$ is referred to as the Dyson index, with the values $\beta = 1,2$ and 4 shown to result from symmetry considerations on the random matrices themselves \cite{Dy62c}.
For (\ref{1.1}) to be normalisable, and thus to correspond to a well defined PDF, it is required in the Laguerre (Jacobi) case that $a > -1$ ($a, b > -1$). For this to hold in the Cauchy case, the exponent $\eta$ must be $N, \beta$
dependent
\begin{equation}\label{1.2}
\eta = - \beta (N + p - 1)/2 - 1 - i q, \quad p,q \in \mathbb R, \: \: \beta p > - 1.
\end{equation}

With the eigenvalues real they can be ordered. For large $N$, the eigenvalues that are at positions $1,2,\dots, M$
(counting from the maximum or minimum as appropriate)
for some $M$ independent of $N$ are said to be at the edge.
There is particular interest in a scaling of the eigenvalues at the edge such that for $N \to \infty$ their expected eigenvalue spacing is of order unity. For example, in the Gaussian case the support of the spectrum is to leading order the interval $(-\sqrt{2N}, \sqrt{2N})$. Since neither of these endpoints represent strict bounds, the terminology soft edge is used. The appropriate (soft) edge scaling for the neighbourhood of the largest eigenvalue is \cite{Fo93}
\begin{equation}\label{1.3}
x_j = \sqrt{2N} + {y_j \over \sqrt{2} N^{1/6}}.
\end{equation}
Thus the eigenvalue spacing of $y_1 > y_2 > \cdots$ is of order unity for $N \to \infty$ and similarly the mean of $y_1$; see also \cite{DF06} and \cite{RRV11}. Changing the sign of the right hand side of (\ref{1.3}), and now labelling the eigenvalues from the smallest gives the same statistical state.

For the Laguerre weight, with $a > - 1$ fixed, the leading order support of the eigenvalues is $(0,4N)$. Now $x=0$ separates the strict constraint that the eigenvalues be positive and for this reason is referred to as a hard edge. While, upon suitable scaling, the limiting statistical state for the Laguerre ensemble soft edge is the same as that for the Gaussian ensemble for the same value of the Dyson index \cite{BEY14,KRV16}, the hard edge scaled state is distinct and in fact depends on $a$
\cite{Fo94b,RR09}. Turning attention now to the Jacobi weight
for $a,b > -1$ fixed, one observes two hard edges, one with exponent $a$ (at $x=0$), and the other with exponent $b$ (at $x=1$). The hard edge scaled statistical states are the same as in the Laguerre case, for the same value of the exponent
and the same value of the Dyson index
\cite[Ch.~7]{Fo10}, \cite{Wi24}.

The edge state for the Cauchy weight is distinct from the soft and hard edge states. In this regard, note that since it is non-zero on the whole real line, there is no hard edge. That there is no soft edge either follows due to there being no concentration of measure effect to create an edge. Rather, the normalized limiting density is $1/(\pi (1 + x^2))$. The edges therefore occur at the extremities $x = \pm \infty$. Their analysis requires a stereographic projection from the real line to the unit circle,
\begin{equation}\label{1.4}
x_j = i {1 + e^{i \theta_j} \over 1 - e^{i \theta_j} },
\end{equation}
which maps $x = \pm \infty$ to the two sides of $\theta = 0$ on the circle. After normalisation, the joint eigenvalue PDF (\ref{1.1}) becomes
\begin{equation}\label{1.5}
P_N(\boldsymbol\theta)
=\frac1{Z_N}\prod_{j=1}^N w_{p,q}(\theta_j)
\prod_{1\leq j<\ell\leq N}|e^{i\theta_\ell}-e^{i\theta_j}|^\beta,\quad
w_{p,q}(\theta) =e^{-q(\theta-\pi)}|1-e^{i\theta}|^{\beta p}
\mathbbm 1_{0 \le \theta < 2 \pi}.
\end{equation}
Here the normalisation $Z_N$ is given by
\begin{equation}\label{eq:cje:partition:function}
Z_N=(2\pi)^N\mathsf M_N(\kappa p+iq,\kappa p-iq;\kappa),
\qquad \kappa=\beta/2,
\end{equation}
where $\mathsf M_N(a,b;\alpha)$ is the Morris integral \cite[Eq. (4.4)]{Fo10}
\begin{equation}\label{eq:hg:morris}
\begin{aligned}
\mathsf M_N(a,b;\alpha)
&:=\int_{[-1/2,1/2]^N}
\prod_{j=1}^N e^{\pi i t_j(a-b)}|1+e^{2\pi i t_j}|^{a+b}
\prod_{j<\ell}|e^{2\pi i t_\ell}-e^{2\pi i t_j}|^{2\alpha}\,d\mathbf t\\
&=\prod_{j=0}^{N-1}
\frac{\Gamma(\alpha j+a+b+1)\Gamma(\alpha(j+1)+1)}
{\Gamma(\alpha j+a+1)\Gamma(\alpha j+b+1)\Gamma(1+\alpha)},
\qquad \mathsf M_0=1.
\end{aligned}
\end{equation}

In \cite[\S 3.9]{Fo10} this is termed the (generalised) circular Jacobi $\beta$ ensemble, denoted here by CJE${}_{(p,q)}$. The simplest case is $p=q=0$, which corresponds to the circular $\beta$ ensemble
\cite[\S 2.8]{Fo10}. Keeping $q=0$ but allowing $p$ to vary, the one-body term in (\ref{1.5}) reads $\prod_{j=1}^N |1 - e^{i \theta_j} |^{\beta p}$. This can be interpreted as resulting from a spectrum singularity (degeneracy) at $\theta = 0$. Thus, for $p \in \mathbb Z^+$ and starting with the circular $\beta$ ensemble with $N+p$ eigenvalues, conditioning $p$ of these to be at $\theta = 0$ (i.e.~requiring that the eigenvalue $z=1$ has degeneracy $p$) gives rise to this term. For $q \ne 0$, the smooth factor $e^{-q(\theta-\pi)}$ has one-sided values $e^{\pi q}$ at $0^+$ and $e^{-\pi q}$ at $2\pi^-$. Their ratio $e^{2\pi q}$ specifies the jump at the singular point. This gives rise to a class of singularities isolated by Fisher and Hartwig in the theory of asymptotics of Toeplitz determinants \cite{FH68}. Works in random matrix theory relating to the circular Jacobi $\beta$ ensemble 
and its scaling about the spectrum singularity
include
\cite{FN01,BO01,BNR09,DKV11,Liu14,FLT21,LV22,AGS22,FS23,BW26}.

\subsection{Correlation functions and the question of higher order terms in their scaled large $N$ expansion at an edge}
Let $p^{(w)}(x_1,\dots,x_N)$ denote (\ref{1.1}) after normalisation. The $k$-point correlation is specified by
\begin{equation}\label{1.6}
\rho_{(k),N}^{(w)}(x_1,\ldots,x_k) = \frac{N!}{(N-k)!} \int_{\mathbb R^{N-k}} p^{(w)}(x_1,\dots,x_N)\,dx_{k+1}\cdots dx_N.
\end{equation}
The case $\beta = 2$ of (\ref{1.1}) is a determinantal point process and thus its correlation functions (\ref{1.6}) are determined by a single correlation kernel $K_N^{(w)}(x,y)$; see e.g.~\cite[Ch.~5]{Fo10}. The cases $\beta = 1$ and 4 are also special, being examples of  Pfaffian point processes, with correlations fully specified by a $2 \times 2$ anti-symmetric kernel; see e.g.~\cite[Ch.~6]{Fo10}. The explicit form of the hard and soft edge limits of these correlations, and that for the spectrum singularity, are given in \cite[Ch.~7]{Fo10}. For the generalised spectrum singularity
$(q \ne 0$) in (\ref{1.5}) the limiting correlation kernels can be found in \cite{BO01} ($\beta = 2$) and
\cite{FLT21} ($\beta = 1,4$). These kernels involve Airy functions at the soft edge and Bessel functions at the hard edge. At the spectrum singularity they involve confluent hypergeometric functions, which reduce to Bessel functions when $q=0$.

Going beyond the question of the scaled limit, a fundamental question is that of the optimal rate of convergence.
At the soft edge, works relating to this question include
\cite{EK06,Jo08,JM12,Ma12,SX22,SX23,CT25,LMZ26}. The point here is that there is some freedom with the choice of centering and scaling. Further specialising to the Gaussian weight
 (to be indicated by the use of a superscript G below), let us consider the soft edge scaled density (one-point correlation) $\rho_{(1),N}^{\rm G,s}(y)$
for definiteness, defined  according to the particular 
centering and scaling identified in \cite{Fo93} by
\begin{equation}\label{1.7}
\rho_{(1),N}^{\rm G,s}(y) := {1 \over \sqrt{2} N^{1/6}}
\rho_{(1),N}^{\rm G}(\sqrt{2N} + y/ (\sqrt{2} N^{1/6})).
\end{equation}
Define the transcendental basis $\{a_1(y), a_2(y), a_3(y) \}$
in terms of Airy functions according to
 \begin{equation}\label{1.17b}
 a_1(y) = ({\rm Ai}(y))^2, \quad  a_2(y) = ({\rm Ai}'(y))^2,
 \quad a_3(y) =  {\rm Ai}(y) {\rm Ai}'(y).
 \end{equation}
For $\beta = 2$ it is known from 
\cite{Fo93} (leading term), \cite{GFF05} (first order correction), \cite{Bo24,Bo25} (second order correction)
that for large $N$
\begin{equation}\label{1.8}
\rho_{(1),N}^{\rm G,s}(y) =
(-y a_1(y) + a_2(y)) + \frac{1}{20}\Big ( -{3 } y^2 a_1(y) + {2 } y a_2(y) + {3 } a_3(y) \Big ) {1 \over N^{2/3}} + {\rm O} \Big ( {1 \over N^{4/3}} \Big ),
 \end{equation} 
 where the ${\rm O} (N^{-4/3})$ term is also given as a
 specific polynomial weighted linear combination of the 
 transcendental basis. In fact a finding of \cite{Bo25} is that the complete large $N$ asymptotic expansion of (\ref{1.8}) is in powers of $N^{-2/3}$, with the functions of $y$ at each order polynomial weighted linear combination of the 
 transcendental basis (\ref{1.17b}); see also
 \cite{FRS26}. 
 
 For $\beta = 1,4$ it follows from
 results in \cite{FFG06} (after correction --- see 
 \cite[Remark 1.7]{BL24} and \cite[Footnote 2]{Bo25}) that
 the leading order correction in the analogue of the expansion in (\ref{1.8}) gives the first order correction to occur at order $N^{-1/3}$, with moreover the corresponding function of $y$ at the order proportional to the derivative of the leading term (the latter is dependent on $\beta$). It was observed in \cite{FT19a} that the recentering $y \mapsto y + (\beta - 2)/(2 \beta N^{1/3})$
 in the RHS of (\ref{1.7}) eliminates this order
 $N^{-1/3}$ term, leading to the optimal rate of convergence at order $N^{-2/3}$ as for $\beta = 2$ (in fact in
 \cite{FT19a} this was explicitly demonstrated for all even 
 $\beta$). A significant development along these lines came about from the works \cite{Bo24,Bo25} where it was demonstrated
 that with all occurrences of $N$ on the right hand side of (\ref{1.7}) replaced by
 \begin{equation}\label{Nd}
N'_{\rm s}:=N+(\beta - 2)/(2 \beta), 
\end{equation}
the complete asymptotic expansion of the newly defined
(recentered and rescaled) soft edge density, for $\beta = 1,4$, proceeds in powers of $(N_{\rm s}')^{-2/3}$. 

Using an approach based on certain linear differential equations satisfied by
(\ref{1.8}) for even $\beta$, and their conjugate Dyson index $4/\beta$, of order $\beta + 1$, consistency with this property has also been demonstrated to hold  for $\beta = 6,8$ and 10
in \cite{FRS26}. In another development, for $\beta =1,4$ the work \cite{Bo25} identifies a transcendental basis extending (\ref{1.17b}) by another two functions
${\rm Ai}(y) {\rm AI}(y), {\rm Ai}'(y) {\rm AI}(y)$, where
\begin{equation}\label{AI}
{\rm AI}(y) := \begin{cases} 1-\int_y^\infty {\rm Ai}(t) \, dt, & \beta = 1 \\
- \int_y^\infty {\rm Ai}(t) \, dt, & \beta = 4, \end{cases}
\end{equation}
in terms of which the successive functions of $y$ in the analogue of (\ref{1.8}) can be expressed as polynomial weighted linear combinations.

In the recent work \cite{FRS26}, for $\beta = 1,2,4$
and the Laguerre weight, properties along the lines described above for the soft edge have been investigated at the hard edge. Introducing the hard edge scaled density according to
\begin{equation}\label{1.7L}
\rho_{(1),N}^{\rm L,h}(y) := {1 \over 4  N_{\rm h}'}
\rho_{(1),N}^{\rm L}\Big (  {y \over 4 N_{\rm h}'}
\Big ), \quad  N_{\rm h}' = N + a/\beta,
\end{equation}
(this shifting of $N$ was identified earlier in
\cite{FT19})
it is demonstrated that the complete asymptotic expansion is
in powers of $(N_{\rm h}')^{-2}$. For $\beta = 2$ the successive terms are shown to be polynomial weighted linear combinations of the transcendental basis
$\{b_1(y), b_2(y), b_3(y) \}$ specified in terms of
Bessel functions
according to
 \begin{equation}\label{1.17L}
b_1(y) = {1 \over y}  ( J_a(\sqrt{y})  )^2, \quad
b_2(y) =  ( J_a'(\sqrt{y})  )^2, \quad
b_3(y) = {1 \over \sqrt{y}}   J_a(\sqrt{y})  J_a'(\sqrt{y}). 
\end{equation} 
For $\beta = 1, 4$ (and with a shifting of $a$ in the Laguerre weight, $a \mapsto (a-1)/2$ for $\beta = 1$
and $a \mapsto a+1$ for $\beta = 4$)
this property was shown to persist upon
the extension of the basis by
a further two functions 
\begin{align}\label{5.21}
    b_4(y)=\frac{1}{\sqrt{y}}J_a(\sqrt{y}){\rm JI}_a(\sqrt{y}),\quad b_5(y)=J_a'(\sqrt{y}){\rm JI}_a(\sqrt{y}),
\end{align}
where 
\begin{align}\label{5.22}
    {\rm JI}_a(y):= \begin{cases}
    \int_y^\infty J_a(t)dt, & \beta = 1, \\
    - \int_0^y J_a(t)dt, & \beta = 4; \end{cases}
\end{align}
cf.~(\ref{AI}).

A result for the hard edge large $N$ expansion without any analogue for the soft edge was also obtained in 
\cite{FRS26}. This applies to the $\beta = 2$
correlation kernel $K_N^{\rm L}(x,y)$. Thus starting from its explicit 
Christoffel-Darboux form in terms of certain hypergeometric polynomials, the Kummer transformation identity satisfied by the latter was used to show that 
its hard edge scaled form
$1/(4 N_{\rm h}') K_N^{\rm L}(x/(4 N_{\rm h}'),y/(4 N_{\rm h}'))$ is an even function of
$N_{\rm h}'$, and thus that its large $N$ asymptotic expansion proceeds in even powers of $(N_{\rm h}')^{-1}$.
Since the correlation kernel determines all the $k$-point correlations for $\beta = 2$, it follows that their large
$N$ asymptotic expansion also has this structure.

The aim of the present work is to carry out a study of the scaling limit about a spectrum singularity for the circular Jacobi $\beta$ ensemble investigating properties analogous to those just revisited for the hard edge of the Laguerre $\beta$ ensemble. Actually, for the special cases $p=q=0$ and
$p=1$, $q=0$
of the (generalised) circular Jacobi $\beta$ ensemble corresponding to the circular $\beta$ ensemble, some such properties are already known from the study \cite{FS26}.
We will begin in Section 2 reviewing the known results in this special case.
For $\beta=1,2,4$ the expansion proceeds in powers of $M^{-2}$, with $M=N$ in the first case and $M=N+1$ in the second, and the explicit leading order correction of the two-point correlation ($p=q=0$) and the one-point correlation
($p=1$, $q=0$) can be exhibited. For all even $\beta$ the recent result from \cite{FS26} establishing that the large $N$ expansion of the correlations is in powers of $N^{-2}$ is recalled, along with the Jack polynomial based hypergeometric
function forms which facilitate this. For even $\beta$, Section 3 takes up the problem of extending the working from \cite{FS26} to the general $(p,q)$ case. In relation to establishing that the large $N$ expansion proceeds via powers of $M^{-2}$, several steps are required: the specification of a Jack polynomial based hypergeometric
function form of the general $k$-point correlation
(Proposition \ref{loc:proposition_hypergeo_sec.prop1_finite_n_rho}); exhibiting that scaled correlations are asymptotically even in $M$ (\S \ref{loc:hypergeometric_expansion_at_the_singular_point.evenness_of_mathcal_r_kn}); proof of the existence of an asymptotic expansion in inverse powers of $M$
(\S \ref{loc:hypergeometric_2}). Moreover, for the one-point density it is possible to use a $\beta$-dimensional integral form of the Jack polynomial based hypergeometric
function to give an explicit second order differential operator which when applied to the limiting density gives the leading correction (Theorem \ref{thm:hg:density:correction}).
This in turn leads to an analogous conjectural relation for the
leading correction to the gap probability generating function
in the same scaling limit (see \eqref{3.DI}); taking $q \to \infty$ and scaling maps this identity to one for the 
Laguerre $\beta$ ensemble at the hard edge (see \eqref{3.DJ}).
The subject matter of Section 4 concerns special function properties of the density expansion for $\beta = 1,2$ and 4.
Certain bases of dimension three ($\beta = 2$) and five ($\beta =1,4$) involving confluent hypergeometric functions are identified, permitting the density and its corrections to be expressed via linear combinations.

\section{Bulk scaled asymptotic structural properties in the cases $p=q=0$ and $p=1,q=0$}
For the ensemble (\ref{1.5}), translation invariance in the case $p=q=0$ gives
\begin{equation}\label{2.1}
\rho_{(k+1),N+1}^{(0,0)}(0,\theta_1,\dots,\theta_k)
= {N + 1 \over 2 \pi} \rho_{(k),N}^{(1,0)}(\theta_1,\dots,\theta_k).
\end{equation} 
Note that the factor ${N + 1 \over 2 \pi}$ here is equal to 
$\rho_{(1),N+1}^{(0,0)}(0)$. The inter-relation (\ref{2.1}) implies that the bulk scaled asymptotic properties of the correlations for CJE${}_{(1,0)}$ can be deduced from those
of CJE${}_{(0,0)}$. As remarked below (\ref{1.5}), the latter corresponds to the circular $\beta$ ensemble.

\subsection{$\beta = 2$}\label{S2.1}
The circular $\beta$ ensemble for $\beta = 2$ is the eigenvalue PDF for $U(N)$ matrices with the Haar measure
\cite{We39}. It is similarly a classical result \cite{Dy62a}
that the eigenvalues in this case are a determinantal point process, and thus the correlations are determined by a single correlation kernel,
\begin{equation}\label{2.2}
\rho_{(k),N}^{(0,0)}(\theta_1,\dots,\theta_k) =
\det \Big [ K_N^{U(N)}(\theta_j, \theta_l) \Big ]_{j,l=1,\dots,k}, \quad  K_N^{U(N)}(\theta , \phi) =
{1 \over 2 \pi} {\sin (N (\theta - \phi)/2) \over
\sin(( \theta - \phi)/2)}.
\end{equation} 
Bulk scaling of the angles to new variables $\{X_k\}$  is to be such that the mean spacing in the new variables is, for large $N$, unity. Thus $\theta_j \mapsto 2 \pi X_j/ M$, where
$M$ is asymptotically equal to $N$ for $N \to \infty$. 
Introduce the power series
\begin{equation}\label{2.4}
{t \over \sin t} = 1 + \sum_{j=1}^\infty a_{2j} t^{2j}, \quad |t| < \pi,
\end{equation} 
(in particular $a_2 = 1/6$, $a_4 = 7/360$, $\dots$).
Choosing $M = N$ we see that the bulk scaled correlation kernel expands as
\begin{equation}\label{2.4a}
{2 \pi \over N} K_N^{U(N)}\Big ( {2 \pi X \over N} , {2 \pi Y \over N} \Big ) = {\sin \pi (X - Y) \over \pi (X - Y)}
\bigg ( 1 + \sum_{j=1}^\infty a_{2j}
\Big ( {\pi (X - Y) \over N} \Big )^{2j}
\bigg ),
\end{equation} 
convergent for all $|X - Y| < N$. 
 On the other hand, choosing e.g.~$M = N + c$
for $c \ne 0$ would give a large $N$ expansion with the first correction of order $1/N$ and related to the leading term by a derivative operation. Thus the choice $c=0$, $M=N$ gives the optimal rate of convergence at speed $N^{-2}$, and moreover the large $N$ expansion proceeds in integer powers of this optimal rate.

Substituting the determinant formula from (\ref{2.2}) in (\ref{2.1}) gives
\begin{eqnarray}\label{2.1a}
 \rho_{(k),N}^{(1,0)}(\theta_1,\dots,\theta_k) = 
{2 \pi \over N + 1} 
\det \Big [ K_{N+1}^{U(N+1)}(\theta_j, \theta_l) \Big ]_{j,l=1,\dots,k+1} \Big |_{\theta_{k+1} = 0} \nonumber \\ =
\det \Big [ K_{N}^{(1,0)}(\theta_j, \theta_l) \Big ]_{j,l=1,\dots,k},
\end{eqnarray}
where 
\begin{equation}\label{2.1b}
 K_{N}^{(1,0)}(\theta, \phi) =
  K_{N+1}^{U(N+1)}(\theta, \phi) -{2\pi\over N+1}K_{N+1}^{U(N+1)}(\theta, 0)
  K_{N+1}^{U(N+1)}(\phi, 0).
 \end{equation}
 The second equality in (\ref{2.1a}) follows by taking the Schur complement of the bottom right entry $K_{N+1}^{U(N+1)}(0,0)=(N+1)/(2\pi)$. This diagonal factor cancels the prefactor $2\pi/(N+1)$, giving the kernel (\ref{2.1b}); see \cite[proof of Prop.~3]{FW15} for similar working, or \cite[Eq.~(3)]{Ni26}. In the bulk $\theta_j \mapsto 2 \pi X_j/M$, we see from (\ref{2.4a}) and (\ref{2.1a}) that the choice $M=N+1$ gives the optimal rate of convergence as O$(1/N^2)$, and moreover the large $N$ expansion to all orders is then in powers of $M^{-2}$. In particular, for this choice of bulk scaling in the density
 we have
 \begin{equation}\label{2.1c}
{2 \pi \over N + 1}   \rho_{(1),N}^{(1,0)} \Big ( {2 \pi 
X \over N+1} \Big ) = 1
-  
\Big ( {\sin \pi X  \over \pi X } \Big )^2
\bigg ( 1 +
\sum_{j=1}^\infty b_{2j}
\Big ( {\pi X  \over N+1} \Big )^{2j} \bigg ),
 \end{equation}
 where, with $\{ a_{2j} \}$ as in (\ref{2.4}) supplemented by
 $a_0=1$, $b_{2j} = \sum_{l=0}^j a_{2(j-l)} a_{2l}$.

\subsection{$\beta = 1$ and $\beta= 4$}\label{S2.2}
The circular $\beta$ ensemble for $\beta =1$ and 4 correspond to Dyson's COE and CSE respectively; see \cite[Ch.~2]{Fo10} for a text book treatment, and \cite{Dy62} for the original work.
The eigenvalues for these couplings are examples of  Pfaffian point processes (see e.g.~\cite[Ch.~6]{Fo10}). Specifically, the $k$-point correlation functions have the functional form
\begin{align*}
    \rho_{(k),N}^{(0,0)}(\theta_1,\dots,\theta_k)={\rm Pf}[K_N^{(\cdot)}(\theta_j,\theta_\ell)]_{j,\ell=1,\dots,k},
\end{align*}
where the kernels are given by $2\times 2$ matrices
\begin{align}\label{K14}
    K^{{\rm COE}}_N(\theta,\phi)=\left[\begin{array}{cc}
        J_N(\theta-\phi) & S_N(\theta-\phi) \\
        -S_N(\theta-\phi) & -D_N(\theta-\phi)
    \end{array}\right],\nonumber\\
    K^{{\rm CSE}}_N(\theta,\phi)=\frac{1}{2}\left[\begin{array}{cc}
        I_{2N}(\theta-\phi) & S_{2N}(\theta-\phi) \\
        -S_{2N}(\theta-\phi) & -D_{2N}(\theta-\phi)
    \end{array}\right].
\end{align}
In these kernels the entries are given by functions
\begin{align*}
    &S_N(\theta)=K_N^{\rm CUE} (\theta, 0) = {1 \over 2 \pi} {\sin (N\theta/2) \over \sin(\theta/2)},\quad D_N(\theta)=\frac{d}{d\theta}S_N(\theta),\\
    & I_N(\theta)=\int_0^\theta S_N(\phi) \,d\phi,\quad J_N(\theta)=I_N(\theta)-\epsilon_N(\theta),
\end{align*}
where $\epsilon_N(\theta)$ depends on the parity of $N$ \cite[\S 11.3]{Me04}
\begin{align*}
    &\epsilon_{2n}(\theta)=\left\{\begin{array}{cc}
        \frac{1}{2}(-1)^m,& 2\pi m<\theta<2\pi(m+1),   \\
        0 & \theta=2\pi m . 
    \end{array}\right. \\
    &\epsilon_{2n+1}(\theta)=\left\{\begin{array}{cc}
        m+\frac{1}{2},& 2\pi m<\theta<2\pi(m+1),   \\
        m & \theta=2\pi m . 
    \end{array}\right.
\end{align*}
In the same bulk scaling as for the $U(N)$ matrices, while $\frac{1}{N}S_N({2 \pi X\over N})$ is even in $N$, the scaled functions $D_N,I_N$ and $J_N$ are odd functions in $N$. Nevertheless, in an expansion of the Pfaffian, the odd functions appear in pairs, and we have that
the $k$-point correlation functions are still even in $N$, as pointed out in \cite{FS26}.
Moreover, it follows from (\ref{2.4a}) that the large $N$ expansion gives rise to a convergent series for each of the functions $S_N, D_N, I_N$, although one must be aware that in the COE case the appearance of $\epsilon_N(\theta)$ introduces a non-analyticity.
Appealing  to (\ref{2.1}), it follows that the large $N$ expansion of $\rho_{(k),N}^{(1,0)}(\theta_1,\dots,\theta_k)$ is in inverse powers of
the square of
$M = N+1$ as for the $\beta = 2$ case, and furthermore gives rise to convergent series. 

For future reference, we make note of the explicit functional forms
of the limiting two-point correlation and its leading correction in the cases
$\beta = 1$ and 4. For this purpose, generally for the spectrum singularity scaled Jacobi circular $\beta$ ensemble, we introduce 
the notation
\begin{equation}\label{eq:bulk:scaled:correlation}
\tilde{\rho}_{(k),N,\beta}^{(p,q)}(\mathbf X)
:=\left(\frac{2\pi}{M}\right)^k
\rho_{(k),N}^{(p,q)}\left(\frac{2\pi\mathbf X}{M}\right),
\quad M = N + p.
\end{equation}
We will see later that this permits the large $N$ expansion in inverse powers of $M^2$,
 \begin{equation}\label{bk}
\Big ( {2 \pi \over M} \Big )^k
 \rho_{(k),N}^{(p,q)}\left ({2 \pi X_1 \over M}, \ldots, {2 \pi X_k \over M} \right)
= \tilde{\rho}_{(k),0, \beta}^{{(p,q)}} \left(X_1, \ldots, X_k\right)
+ {1 \over M^2}\tilde{\rho}_{(k),1, \beta}^{{(p,q)}} \left(X_1, \ldots, X_k\right) + \cdots
\end{equation} 
Reading off  from \cite[Prop.~3.1]{FS26}, we have
that in the case $k=2$ of the two-point correlation with $(p,q)=(0,0)$
 \begin{align}\label{bk0}
&  \tilde{\rho}_{(2),0,\beta=1 }^{(0,0)}(X,0)=
1-\bigg(\frac{\sin \pi X}{\pi X}\bigg)^{2}+\frac{(\sin\pi X-\pi X\cos\pi X)(\pi {\rm sgn}(X)-2{\rm Si}(\pi X))}{2\pi^2X^2} \nonumber \\
& \tilde{\rho}_{(2),1,\beta=1 }^{(0,0)}(X,0)=
\frac{1}{{12 }}\left(-4 \sin ^2(\pi  X)-\frac{2 (\sin (\pi  X)-\pi  X \cos (\pi 
   X))^2}{\pi ^2 X^2}\right.  \nonumber\\
   &\hspace*{3cm} -(\pi{\rm sgn}(X) -2 {\rm Si}(\pi  X)) (\sin (\pi  X)+\pi  X \cos
   (\pi  X))\bigg)  \nonumber \\
& \tilde{\rho}_{(2),0,\beta=4 }^{(0,0)}(X,0)=
1-\left(\frac{\sin 2\pi X}{2\pi X}\right)^2
-\frac{{\rm Si}(2\pi X)(\sin 2\pi X -2\pi X \cos 2\pi X)}{(2\pi X)^2}, \nonumber\\
&\tilde{\rho}_{(2),1,\beta=4 }^{(0,0)}(X,0)=
\frac1{24}\left[-2\sin^2t-\frac{(\sin t-t\cos t)^2}{t^2}
+{\rm Si}(t)(\sin t+t\cos t)\right] \bigg |_{t = 2 \pi X},
   \end{align}
   where $
    {\rm Si}(x):=\int_0^x \frac{\sin t}{t}dt$. 
    These explicit functional forms are supplemented
by those for $\beta =2$,
\begin{equation}\label{2.4a1}
\tilde{\rho}_{(2),0,\beta=2 }^{(0,0)}(X,0)=
1-\left(\frac{\sin \pi X}{\pi X}\right)^2, \qquad
 \tilde{\rho}_{(2),1,\beta=2 }^{(0,0)}(X,0)=
 -{1 \over 3} (\sin \pi X)^2,
 \end{equation} 
 as follows from \eqref{2.2} and \eqref{2.4a}.
    The leading order functional forms (limit laws) in these formulas are classical in random matrix theory
    \cite{Me04}. A recent result observes \cite{FS26} that the first correction relates to the limit law by the differential identity 
  \begin{equation}\label{2.4a2}  
  \tilde{\rho}_{(2),1,\beta }^{(0,0)}(X,0)=
  - {1 \over 6 \beta} {d^2 \over d X^2} \Big ( X^2
  \tilde{\rho}_{(2),0,\beta }^{(0,0)}(X,0) \Big ).
 \end{equation}  

    Now with $(p,q)=(1,0)$ and thus $M=N+1$ in \eqref{bk}, 
we have from (\ref{2.1}) that for general $\beta > 0$
\begin{equation}\label{bk2}
\tilde{\rho}_{(1),0, \beta}^{{(1,0)}}(X) =  \tilde{\rho}_{(2),0, \beta}^{{(0,0)}}(X,0), \quad
\tilde{\rho}_{(1),1, \beta}^{{(1,0)}}(X) =  \tilde{\rho}_{(2),1, \beta}^{{(0,0)}}(X,0).
\end{equation} 
Thus from (\ref{bk0}) we have available the exact functional form of these quantities for $\beta = 1$ and 4 (and $\beta = 2$ too, from the results of \S \ref{S2.1}). 
The differential identity \eqref{2.4a2} tells us
\begin{equation}\label{bk2a}
 \tilde{\rho}_{(1),1,\beta }^{(1,0)}(X)=
  - {1 \over 6 \beta} {d^2 \over d X^2} \Big ( X^2
  \tilde{\rho}_{(1),0,\beta }^{(1,0)}(X) \Big ).
\end{equation} 
Theorem \ref{thm:hg:density:correction} below generalises this for all even $\beta$, and conjecturally for all 
$\beta > 0$.

\subsection{Even $\beta$}
The special structure for $\beta =2$ used in \S \ref{S2.1} is that of a determinantal point process, and that for $\beta = 4$ used in \S \ref{S2.2} is that of a Pfaffian point process.
It is furthermore the case that the correlations for these couplings have the special property of being Laurent polynomials in $\{ e^{i \theta_j} \}_{j=1,\dots,k}$. 
With $(p,q) = (0,0)$, this latter property is true for all even $\beta$ in  the PDF (\ref{1.5}), a fact which provides the starting point for the determination of the corresponding $k$-point function in terms of particular Jack polynomial based hypergeometric functions \cite{Fo92}. For present purposes, we will reference texts
\cite[Ch.~VI.6]{Ma95}, \cite[Ch.~12]{Fo10}, \cite[Ch.~7]{KK09} for the definition and basic properties of the Jack polynomials. Let $\lambda=(\lambda_1,\ldots,\lambda_m)$ be a partition with degree $|\lambda|=\sum_i\lambda_i$, and length $\ell(\lambda)=\#\{i:\lambda_i>0\}$. Write $P_\lambda^{(\alpha)}(\mathbf z)$ for the monic Jack polynomial in $m$ variables $\mathbf z=(z_1,\dots,z_m)$, where $\alpha > 0$ is a parameter. Thus $P_\lambda^{(\alpha)}$ is homogeneous of degree $|\lambda|$, and for $m=1$ it is the monomial $z_1^{\lambda_1}$. We reserve $\kappa=\beta/2$ for the half Dyson index; partitions are always denoted by $\lambda$.

For a box $s=(i,j)$ of the Young diagram, define the arm and leg lengths by
\begin{equation*}
a_\lambda(s)=\lambda_i-j,\qquad
l_\lambda(s)=\lambda'_j-i,\qquad
\lambda'_j=\#\{r:\lambda_r\geq j\}.
\end{equation*}
Here $\lambda'$ is the conjugate partition. With $(u)_n=u(u+1)\cdots(u+n-1)$ and $(u)_0=1$, the generalised Pochhammer symbol and hook length are
  \begin{equation}\label{4.3m}
[u]_\lambda^{(\alpha)}
=\prod_{i=1}^{m}\left(u-\frac{i-1}{\alpha}\right)_{\lambda_i},
\qquad
h'_\lambda(\alpha)
=\prod_{s\in\lambda}\{\alpha(a_\lambda(s)+1)+l_\lambda(s)\},
\end{equation}
see e.g. \cite[Eq.~(3.4)]{Fo24}. The associated hypergeometric series is
\begin{equation}\label{3.40}
\prescript{}{r}{F}_s^{(\alpha)}(a_1,\ldots,a_r;b_1,\ldots,b_s;\mathbf z)
=\sum_{\ell(\lambda)\leq m}
\frac{\alpha^{|\lambda|}}{h'_\lambda(\alpha)}
\frac{\prod_{j=1}^r[a_j]_\lambda^{(\alpha)}}{\prod_{j=1}^s[b_j]_\lambda^{(\alpha)}}
P_\lambda^{(\alpha)}(\mathbf z),
\end{equation}
see e.g.~\cite[\S 13.1]{Fo10}. The sum is over all partitions $\lambda_1\geq\cdots\geq\lambda_m\geq0$, and conventionally the sum is performed in order of increasing total degree $|\lambda|$. The letters $r,s$ here count parameters and are unrelated to the ensemble parameters $p,q$. In particular, ${}_1F_1^{(\alpha)}(b;c;\mathbf z)$ is obtained from the ${}_2F_1^{(\alpha)}(a,b;c;\mathbf z)$ series by omitting $[a]_\lambda^{(\alpha)}$.

For even $\beta$, the result of \cite{Fo92} (see also \cite[Prop.~13.2.1]{Fo10}) gives the following evaluation of the bulk scaled $k$-point correlation \eqref{bk} of the circular $\beta$ ensemble with $M=N$ in terms of the generalized hypergeometric function:
\begin{multline}\label{4.5}
\tilde{\rho}_{(k),N,\beta}^{(0,0)}\left(X_1, \ldots, X_k\right)= \frac{(N-k+1)_k\Gamma(1+\beta/2)^N}{N^k\Gamma\left(\frac{\beta N}{2}+1\right)}\prod_{1\leq j<l\leq k}|e^{2\pi iX_l/N}-e^{2\pi iX_j/N}|^\beta \\
     \times \mathsf M_{N-k}(k \beta / 2, k \beta / 2; \beta / 2) \prod_{l=2}^{k}e^{\pi i\beta(X_l-X_1)(N-k)/N}\\
     \times \prescript{}{2}{F}_1^{(\beta/2)} \left(-N+k, k ; 2 k ; 1-t_1, \ldots, 1-t_{(k-1) \beta}\right),
\end{multline}
where 
\begin{align*}
    t_l:=e^{-2 \pi i\left(X_j-X_1\right) / N}, \quad l=1+(j-2) \beta, \ldots,(j-1) \beta, \quad (j=2, \ldots, k),
\end{align*}
with the Morris integral defined in \eqref{eq:hg:morris}.
We note that the RHS of (\ref{4.5}) gives meaning to $\tilde{\rho}_{(k),N,\beta}^{(0,0)}$ for continuous $N$.
Using a key transformation property of ${\vphantom{F}}_2^{\mathstrut} F_1^{(\beta/2)}$, and functional properties of the gamma function,
this was shown
in \cite[Prop.~4.1]{FS26} to be even in $N$. Hence, if the correlation
$\tilde{\rho}_{(k),N,\beta}^{(0,0)}$ permits a $1/N$ expansion (for $k=2$ this is immediate from an integral form from \cite{Fo94j}, \cite[Prop. 13.2.2, after deleting a spurious prefactor $( \beta N/2)!$]{Fo10}; for general $k$ the series form of
$ {}_2F_1^{(\beta/2)}$ can be used to exhibit this as is implied by Lemma \ref{lem:hg:convergence} below), it follows that such an expansion contains only even powers, as already established for $\beta = 2, 4$ (and $\beta = 1$).

The functional form of $\tilde{\rho}_{(k),0,\beta}^{(0,0)}$,
that is the $N \to \infty$ limit of \eqref{4.5}, involves the generalized hypergeometric function ${\vphantom{F}}_1^{\mathstrut} F_1^{(\beta/2)}$ \cite{Fo92},
\cite[Prop.~13.2.3]{Fo10}. There is also a $\beta$-dimensional integral form. Both are listed in \S \ref{S3} in the context of their analogues for the general $(p,q)$. A surprising recent development, that relates to linear matrix differential equation characterisations \cite{QV25,FK22,Fa26}, gives for $\beta = 6$ a functional form involving only one-dimensional integrals of certain Bessel functions \cite{QQYVV26}. We remark that the differential identity \eqref{2.4a2} then implies an analogous functional form for the first correction in the case $\beta = 6$. 
The limiting functional form for $\beta = 6$ is one of several very recent
advances relating to aspects of the bulk correlations for the
circular $\beta$ ensemble \cite{As26,AN26,Fa26a,DM26,BH26,LQVV26,AS26,Go26}.

With it established that, for even $\beta$, the $(k+1)$-point correlation for the circular $\beta$ ensemble is even in $N$, the identity (\ref{2.1}) tells us that the $k$-point correlation
for the $(p,q) = (1,0)$ case of the circular Jacobi $\beta$ ensemble is even in the variable $M = N + 1$.

\subsection{Implications for the scaled gap probability generating function}
Let $\tilde{E}_{N,\beta}^{(p,q)}(k;(0,s))$ denote the probability of $k$ eigenvalues in the interval $(0,s)$ of the scaled circular Jacobi $\beta$-ensemble, with scaling as defined in
\eqref{eq:bulk:scaled:correlation}. The corresponding generating function
\begin{equation}\label{3.48}
\tilde{\mathcal E}_{N}^{(p,q)}((0,s);\xi) =
\sum_{k=0}^N (1 - \xi)^k 
\tilde{E}_{N,\beta}^{(p,q)}(k;(0,s))
\end{equation}
is related to the correlation functions by the well known formula (see e.g.~\cite[\S 9.1]{Fo10})
\begin{equation}\label{3.49}
\tilde{\mathcal E}_{N}^{(p,q)}((0,s);\xi) = 1 +
\sum_{k=1}^N {(-\xi)^k \over k!}
\int_{(0,s)^k} \tilde{\rho}_{(k),N,\beta}^{(p,q)}(x_1,\dots,x_k) \, dx_1 \cdots dx_k.
\end{equation}
This combined with \eqref{bk} implies, subject to assumptions on the nature of the error term not addressed here
\cite[Lemma 2.1]{BFM17}, an expansion of the same structure
\begin{align}\label{3.26S}
\tilde{\mathcal E}_{N}^{(p,q)}((0,s);\xi)  =
\tilde{\mathcal E}^{(p,q)}_{0,\beta}((0,s);\xi)
+\frac{1}{M^2}\tilde{\mathcal E}^{(p,q)}_{1,\beta}((0,s);\xi) +\frac{1}{M^4}
\tilde{\mathcal E}^{(p,q)}_{2,\beta}((0,s);\xi)+\cdots.
\end{align}

For $(p,q)=(0,0)$ and $\beta = 1,2$ and 4 the expansion
\eqref{3.26S}
has been established in \cite{BFM17}. In the recent work
\cite{FS26}, it was established that for these same cases 
the first correction relates to the limit law via the differential identity
\begin{equation}\label{2.DI}  
 \tilde{\mathcal E}^{(0,0)}_{1,\beta}((0,s);\xi) =
  - {s^2 \over 6 \beta} {d^2 \over d s^2} 
  \tilde{\mathcal E}^{(0,0)}_{0,\beta}((0,s);\xi),
 \end{equation}
cf.~\eqref{2.4a2}, and moreover evidence was provided for its validity for general $\beta > 0$. In fact following an idea
put forward in \cite{Bo25}, knowledge of \eqref{2.4a2} together with an assumption of a second order differential operator relation linking $ \tilde{\mathcal E}^{(0,0)}_{1,\beta}((0,s);\xi)$ to  $\tilde{\mathcal E}^{(0,0)}_{0,\beta}((0,s);\xi)$, and which moreover is independent of $\xi$, allows
\eqref{2.DI} to be deduced from \eqref{2.4a2}. The  recent work \cite{AB26} gives a different derivation of 
\eqref{2.DI} for $\beta = 2$, and moreover also specifies differential operators $\mathcal D_j$ of order $2j$  such that
$ \tilde{\mathcal E}^{(0,0)}_{j,\beta=2}((0,s);\xi) =
\mathcal D_j \tilde{\mathcal E}^{(0,0)}_{0,\beta=2}((0,s);\xi)$ for $j=2,3$

It is easy to see from \eqref{3.49} that 
\begin{equation}\label{3.49r}
  \tilde{\mathcal E}_{N-1}^{(1,0)}((0,s);\xi)
= - {1 \over \xi}  {d \over d s}  \tilde{\mathcal E}_{N}^{(0,0)}((0,s);\xi).
\end{equation}
At $\xi=0$ the right hand side is understood by continuity and equals one. Hence, by differentiating \eqref{2.DI} we conclude
\begin{equation}\label{2.DIs}  
 \tilde{\mathcal E}^{(1,0)}_{1,\beta}((0,s);\xi) =
  -{1 \over 6 \beta} \bigg ( {d \over ds} s^2  {d \over d s} 
  \bigg )
  \tilde{\mathcal E}^{(1,0)}_{0,\beta}((0,s);\xi).
 \end{equation}

 \begin{remark}
 The expansion \eqref{3.26S} in the case $\beta = 2$ has application to the study of the statistical properties of the Riemann zeros at large height \cite{BBLM06,FM15,BFM17}. More recently, in relation to the same application, it has been demonstrated that the same expansion for the distribution of the ratio of a spacing and its next neighbour has its first correction at order $1/N^4$ \cite{Ni26}.

 \end{remark}

\section{Asymptotic structural properties of $k$-point correlations for general $(p,q)$ at the spectrum singularity --- even $\beta$}\label{S3}

In this section, we consider the $k$-point correlation of the  circular Jacobi $\beta$ ensemble with parameters satisfying
\begin{equation}
\label{eq:hg:assumptions}
\beta=2\kappa\in 2\mathbb N,\qquad
k\in\mathbb N,\qquad p>-\frac1\beta,\qquad q\in\mathbb R,
\end{equation}
and the parameters are fixed as  $N\geq k$ tends to infinity.
With shifted parameter $M=N+p,\, h=M^{-1}$, form the spectrum singularity scaled correlations
\begin{equation}
\label{eq:hg:scaling}
\mathcal R_{k,N}(\mathbf x)
=\left(\frac2M\right)^k
\rho_{(k),N}^{(p,q)}\left(\frac{2x_1}{M},\ldots,\frac{2x_k}{M}\right).
\end{equation}
For $x_j<0$, the corresponding angle is reduced modulo $2\pi$. We first work with all $x_j>0$, and later give the formula for every fixed choice of signs. With this scaling, the density $\mathcal R_{1,N}$ has asymptotic background density~$1 /\pi$. The unit-background scaled correlations are recovered by
\begin{equation}
\label{eq:hg:unit:scaling}
\tilde{\rho}_{(k),N,\beta}^{(p,q)}(\mathbf X)
=\pi^k\mathcal R_{k,N}(\pi\mathbf X)
=\left(\frac{2\pi}{M}\right)^k
\rho_{(k),N}^{(p,q)}\left(\frac{2\pi\mathbf X}{M}\right),
\end{equation}
as is consistent with the notation \eqref{eq:bulk:scaled:correlation}.
Let $z^{[m]}$ denote $m$ repetitions of $z$. The correlation function for the circular Jacobi $\beta$ ensemble can be expressed in terms of the hypergeometric function ${}_2F_1^{(\kappa)}$ introduced in \eqref{3.40}.
\begin{proposition}
\label[proposition]{loc:proposition_hypergeo_sec.prop1_finite_n_rho}
The $k$-point correlation function for the circular Jacobi $\beta$ ensemble is, for $\beta$ even, given by
\begin{equation}
\begin{aligned}
\label{eq:hg:finite:correlation}
\rho_{(k),N}^{(p,q)}(\boldsymbol\theta)
={}&\mathcal C_{N,k}
\prod_{j=1}^k w_{p,q}(\theta_j)
\prod_{j<\ell}|e^{i\theta_\ell}-e^{i\theta_j}|^\beta\\
&\times e^{i\kappa(N-k)\sum_j\theta_j}
\prescript{}{2}{F}_1^{(\kappa)}\left(k-N,p+k-\frac{iq}{\kappa};2p+2k;\mathbf z(\boldsymbol\theta)\right),
\end{aligned}
\end{equation}
where $0<\theta_j<2\pi$ and
\begin{equation}
\label{eq:hg:finite:parameters}
\mathbf z(\boldsymbol\theta)
=\big((1-e^{-i\theta_1})^{[\beta]},\ldots,(1-e^{-i\theta_k})^{[\beta]}\big),
\end{equation}
and the normalisation constant is given by
\begin{equation}
\label{eq:hg:finite:constant}
\mathcal C_{N,k}
=\frac{N!}{(N-k)!(2\pi)^k}
\frac{\mathsf M_{N-k}(\kappa(p+k)+iq,\kappa(p+k)-iq;\kappa)}
{\mathsf M_N(\kappa p+iq,\kappa p-iq;\kappa)}.
\end{equation}
\end{proposition}
\begin{proof}
The correlation function is given by \eqref{1.6} with the substitution \eqref{1.5}.
By  \cite[Eq.~(1.15) combined with Prop.~3.1, parameters $b=\kappa p-iq,\, N\to N-k,\,m=\kappa k$]{Liu14},
one sees that this correlation function can be expressed as the stated hypergeometric function in \eqref{eq:hg:finite:correlation}.
The remaining normalisation constant can be found directly by considering the normalisation of the hypergeometric function
(equal to unity at zero argument). Divide $\rho_{(k),N}^{(p,q)}(\boldsymbol\theta)$ by its $\theta$-dependent one-body and Vandermonde factors, and let $\theta_{j}\to{0}$. Each unobserved particle acquires the factor $|1-e^{i\theta}|^{\beta k}$, so the remaining integral is equivalent to the Morris integral with $p$ replaced by $p+k$. Since the hypergeometric factor and the phase tend to one, the same Morris integral appears in the numerator of $\mathcal C_{N,k}$. 
\end{proof}
\subsection{Reflection symmetry and the gamma prefactor}\label{S3.1}
\label{loc:hypergeometric_expansion_at_the_singular_point.evenness_of_mathcal_r_kn}
In this subsection, we demonstrate the asymptotic evenness in $M=N+p$ of the scaled correlation $\mathcal R_{k,N}(\mathbf x)$ as $M\to\infty$. We first identify the $M$ dependent part in $\mathcal C_{N,k}$.
\begin{lemma}
\label[lemma]{lem:hg:gamma:cancellation}
In the case $N>2k$, the finite prefactor has the exact expression
\begin{equation}
\label{eq:hg:paired:gamma}
\mathcal C_{N,k}
=\mathcal D_k\prod_{j=0}^{k-1}
\frac{\Gamma(\kappa M+r_j+1)}{\Gamma(\kappa M-r_j)}.
\end{equation}
where $r_j=\kappa(p+j)$, and
\begin{equation}
\begin{aligned}
\label{eq:hg:constants}
\mathcal D_k=
\frac{\Gamma(1+\kappa)^k}{(2\pi\kappa)^k}
\prod_{j=0}^{k-1}\frac{
\Gamma(r_j+1+iq)\Gamma(r_j+1-iq)}
{\Gamma(\kappa(2p+k+j)+1)\Gamma(\kappa(2p+j)+1)}.
\end{aligned}
\end{equation}
\end{lemma}

\begin{proof}
Substitute \eqref{eq:hg:morris} into \eqref{eq:hg:finite:constant}. For the factors involving $2p$, shift the numerator index by $2k$ and cancel the common indices $2k,\ldots,N-1$. The remaining factors are
\begin{equation*}
\prod_{j=0}^{k-1}
\frac{\Gamma(\kappa(N+2p+j)+1)}
{\Gamma(\kappa(2p+j)+1)\Gamma(\kappa(2p+k+j)+1)}.
\end{equation*}
For the conjugate gamma factors, shift the denominator index by $k$ and cancel the common indices $k,\ldots,N-1$. This leaves
\begin{equation*}
\prod_{j=0}^{k-1}\Gamma(r_j+1+iq)\Gamma(r_j+1-iq).
\end{equation*}
Finally, $\Gamma(\kappa s+1)=\kappa s\,\Gamma(\kappa s)$ yields
\begin{equation*}
\begin{aligned}
\frac{N!}{(N-k)!}
\frac{\prod_{s=1}^{N-k}\Gamma(\kappa s+1)}
{\prod_{s=1}^{N}\Gamma(\kappa s+1)}
=\prod_{s=N-k+1}^{N}\frac{s}{\Gamma(\kappa s+1)}=\kappa^{-k}\prod_{j=0}^{k-1}\frac1{\Gamma(\kappa(N-j))}.
\end{aligned}
\end{equation*}
Combining these formulas gives
\begin{equation*}
\begin{aligned}
\mathcal C_{N,k}
&=\frac{\Gamma(1+\kappa)^k}{(2\pi\kappa)^k}
\frac{\prod_{j=0}^{k-1}
\Gamma(r_j+1+iq)\Gamma(r_j+1-iq)}
{\prod_{j=0}^{2k-1}\Gamma(\kappa(2p+j)+1)}
\times\prod_{j=0}^{k-1}
\frac{\Gamma(\kappa(N+2p+j)+1)}{\Gamma(\kappa(N-j))}\\
&=\mathcal D_k\prod_{j=0}^{k-1}
\frac{\Gamma(\kappa M+r_j+1)}{\Gamma(\kappa M-r_j)}.
\end{aligned}
\end{equation*}
\end{proof}

Now we present a factorized form for the scaled correlation function $\mathcal R_{k,N}(\mathbf x)$. To extend $\mathcal R_{k,N}(\mathbf x)$ to the negative side of the singularity (in which case the scaling $\theta=2\pi+2x/M$ with $x<0$ is taken), we introduce a sign vector $\boldsymbol\sigma = (\sigma_1,\dots,\sigma_k) \in\{-1,1\}^k$, and write
\begin{equation}
\label{eq:hg:weight}
W_{\boldsymbol\sigma}(\mathbf x)
=e^{\pi q\sum_j\sigma_j}
\prod_j|x_j|^{\beta p}\prod_{j<\ell}|x_\ell-x_j|^\beta,
\qquad \sigma_jx_j>0.
\end{equation}
Let $\operatorname{sinc}t:=\sin t/t$ with $\operatorname{sinc}(0):=1$, and define the following quantities
\begin{equation}
\begin{aligned}
\label{eq:hg:three:factors}
&d_k=k+\beta pk+\frac{\beta k(k-1)}2,\quad \mathcal A_k=2^{d_k}\kappa^{d_k}\mathcal D_k,\\
&G_r(z)=\frac{\Gamma(z+r+1)}{\Gamma(z-r)z^{2r+1}},\qquad
\mathcal G_k(h)=\prod_{j=0}^{k-1}G_{r_j}(\kappa/h),\\
&\mathcal S_k(h;\mathbf x)=
\prod_j\operatorname{sinc}(hx_j)^{\beta p}
\prod_{j<\ell}\operatorname{sinc}(h(x_\ell-x_j))^\beta,\\
&H_k(h;\mathbf x)=
e^{\sum_j\{-2qhx_j+i\beta(1-(p+k)h)x_j\}}\\
&\hspace{5mm}\times \prescript{}{2}{F}_1^{(\kappa)}
\left(p+k-h^{-1},p+k-\frac{iq}{\kappa};2p+2k;
\big((1-e^{-2ihx_1})^{[\beta]},\ldots,(1-e^{-2ihx_k})^{[\beta]}\big)\right).
\end{aligned}
\end{equation}
Then straightforward calculation shows that the scaled correlation can be expressed as
\begin{equation}
\label{eq:hg:factorization}
\mathcal R_{k,N}(\mathbf x)
=\mathcal A_k W_{\boldsymbol\sigma}(\mathbf x)
\mathcal G_k(h)\mathcal S_k(h;\mathbf x)H_k(h;\mathbf x).
\end{equation}
The following lemma establishes the evenness of the hypergeometric part $H_k(h;\mathbf{x})$.
\begin{lemma}
\label[lemma]{lem:hg:reflection}
Let $H_k(h;\mathbf{x})$ be extended locally to negative $h$. Then it satisfies the reflection relation
\begin{equation}
\label{eq:hg:reflection}
H_k(-h;\mathbf x)=H_k(h;\mathbf x).
\end{equation}
\end{lemma}
\begin{proof}

This identity is a simple consequence of the hypergeometric function transformation formula \cite[Proposition 13.1.6]{Fo10}

\begin{equation}
\label{eq:hg:pfaff}
\prescript{}{2}{F}_1^{(\kappa)}(a,b;d;\mathbf z)
=\prod_{\ell=1}^{m}(1-z_\ell)^{-b}
\prescript{}{2}{F}_1^{(\kappa)}
\left(d-a,b;d;\left(-\frac{z_\ell}{1-z_\ell}\right)_{\ell=1}^{m}\right).
\end{equation}
After applying the transform, the first parameter in the hypergeometric function changes from $p+k-h^{-1}$ to $p+k+h^{-1}$ since the denominator parameter is $2(p+k)$. Moreover,
\begin{equation*}
-\frac{1-e^{-2ihx_j}}{e^{-2ihx_j}}=1-e^{2ihx_j}
\end{equation*}
gives the multiplier in \eqref{eq:hg:pfaff} as $e^{2i\beta(p+k-iq/\kappa)h\sum_jx_j}$. With $c=p+k$, the exponential factor in $H_k(h;\mathbf{x})$ then becomes
\begin{equation*}
e^{\sum_j\{-2qhx_j+i\beta(1-ch)x_j+2i\beta(c-iq/\kappa)hx_j\}}
=e^{\sum_j\{2qhx_j+i\beta(1+ch)x_j\}},
\end{equation*}
which is exactly the exponential defining $H_k(-h;\mathbf x)$. 
\end{proof}
Now we turn to the quantity $\mathcal G_k(h)$. In the case $\beta p$ is a nonnegative integer (as for the circular ensemble treated in \cite{FS26}), each $2r_j$ is also an integer, and
\begin{equation*}
G_{r_j}(z)=\prod_{s\in\{-r_j,-r_j+1,\ldots,r_j\}}(1+s/z).
\end{equation*}
The factors pair under $s\mapsto-s$, giving an exactly even polynomial in $z^{-1}$. For general $p$, taking the large $M$ limit is essential. The following lemma is required.
\begin{lemma}
\label[lemma]{lem:hg:gamma:asymptotics}
For fixed real $r$, as $z\to+\infty$,

\begin{equation}
\label{eq:hg:gamma:asymptotics}
\log G_r(z)\sim
-\sum_{\ell\geq1}
\frac{B_{2\ell+1}(r+1)}{\ell(2\ell+1)z^{2\ell}},
\end{equation}
where $B_n(u)$ is the Bernoulli polynomial defined by
\begin{equation*}
\frac{t e^{ut}}{e^t-1}=\sum_{n=0}^{\infty}B_n(u)\frac{t^n}{n!}.
\end{equation*}
After truncation through $z^{-2L}$, the remainder in \eqref{eq:hg:gamma:asymptotics} is $O(z^{-2L-2})$. The corresponding expansion of $G_r$ also contains only even powers.
\end{lemma}
\begin{proof}

The logarithmic gamma expansion \cite[Eq. (5.11.8)]{DLMF} gives
\begin{equation*}
\log\frac{\Gamma(z+a)}{\Gamma(z+b)}-(a-b)\log z
\sim\sum_{n\geq1}\frac{(-1)^{n+1}\{B_{n+1}(a)-B_{n+1}(b)\}}
{n(n+1)z^n}.
\end{equation*}
For $G_r(z)$, the parameters are set to be $a=r+1$, $b=-r=1-a$. The generating function implies the symmetry $B_n(1-a)=(-1)^nB_n(a)$. Hence all odd inverse powers vanish, while the term with $n=2\ell$ is the one displayed in \eqref{eq:hg:gamma:asymptotics}. Exponentiation of a finite asymptotic expansion preserves the remainder order and parity.
\end{proof}
In particular,
\begin{equation}
\begin{aligned}
\label{eq:hg:contact:coefficients}
\log\mathcal G_k(h)&\sim\sum_{\ell\geq1}g_{k,2\ell}h^{2\ell},\qquad
g_{k,2\ell}=-\frac1{\ell(2\ell+1)\kappa^{2\ell}}
\sum_{j=0}^{k-1}B_{2\ell+1}(r_j+1),\\
\mathcal G_k(h)&=1+g_{k,2}h^2+
\left(g_{k,4}+\frac12g_{k,2}^2\right)h^4+O(h^6).
\end{aligned}
\end{equation}
For fixed $N$ and $\boldsymbol\sigma$, one can define the normalized contact limit as
\begin{equation*}
\lim_{\substack{\mathbf x\to\mathbf0\\
x_j\ne x_\ell\ (j\ne\ell)}}
\frac{\mathcal R_{k,N}(\mathbf x)}{W_{\boldsymbol\sigma}(\mathbf x)}
=\mathcal A_k\mathcal G_k(h),
\end{equation*}
which follows from the fact $\mathcal S_k(h;\mathbf0)=H_k(h;\mathbf0)=1$. In this regard, \eqref{eq:hg:contact:coefficients} can be viewed as a boundary value expansion at the singular point.
\subsection{Existence of an even asymptotic expansion}
\label{loc:hypergeometric_2}
\begin{lemma}
\label[lemma]{lem:hg:convergence}
For fixed $\beta \in 2\mathbb{N},\, p \in \mathbb{C},\,q\in \mathbb{R}$ with $\operatorname{Re}p>-1/\beta$  and every bounded complex coordinate polydisc, $H_k(h;\mathbf x)$ extends holomorphically to a neighborhood of $h=0$, uniformly on that polydisc. Its Taylor series and every fixed finite number of coordinate derivatives converge uniformly on smaller compact sets. 
\end{lemma}

\begin{proof}
Let $m=k\beta$ and $c=p+k$, and write the repeated arguments as $z_\ell(h)=h u_\ell(h)$. The functions $u_\ell$ are holomorphic at $h=0$ and have values $2ix_j$ in the $j$th block. Homogeneity of the Jack polynomials gives $P_\lambda^{(\kappa)}(\mathbf z)=h^{|\lambda|}P_\lambda^{(\kappa)}(\mathbf u)$. The factor $h^{|\lambda|}$ removes the apparent pole in each summand:
\begin{equation}
\label{eq:hg:removable:terms}
h^{|\lambda|}[c-h^{-1}]_\lambda^{(\kappa)}
=\prod_{i=1}^m\prod_{v=0}^{\lambda_i-1}
\left\{-1+h\left(c-\frac{i-1}{\kappa}+v\right)\right\}.
\end{equation}
Fix a small disk on which $|u_\ell(h)|\leq U$ uniformly over the chosen coordinate polydisc. Choose a smaller radius $\delta$ with $\delta U<1$, and fixed positive real numbers $A,B$ sufficiently large such that, for $|h|\leq\delta$,
\begin{equation*}
\left|h^{|\lambda|}[c-h^{-1}]_\lambda^{(\kappa)}\right|
\leq\delta^{|\lambda|}[A]_\lambda^{(\kappa)},
\qquad
|[p+k-\frac{iq}{\kappa}]_\lambda^{(\kappa)}|\leq[B]_\lambda^{(\kappa)}.
\end{equation*}
For example, any choice of $A,B$ such that $A-(m-1)/\kappa\geq\delta^{-1}+|c|+(m-1)/\kappa$ and $B-(m-1)/\kappa\geq\left|p+k-\frac{iq}{\kappa}\right|+(m-1)/\kappa$ would be suitable. For the denominator, note that the assumption $\operatorname{Re}p>-1/\beta$ implies
\begin{equation}
\label{eq:hg:denominator:bound}
2\operatorname{Re}p+2k-\frac{m-1}{\kappa}=2\operatorname{Re}p+\frac1\kappa>0.
\end{equation}
The elementary Pochhammer ratio estimate gives
\begin{equation*}
\frac{[B]_\lambda^{(\kappa)}}{|[2p+2k]_\lambda^{(\kappa)}|}
\leq\frac{[B]_\lambda^{(\kappa)}}{[2\operatorname{Re}p+2k]_\lambda^{(\kappa)}}
\leq C(1+|\lambda|)^s
\end{equation*}
for some fixed nonnegative integer $s$ and $C>0$; this follows from the basic estimate $\Gamma(n+a)/\Gamma(n+b)=O((1+n)^{a-b})$. On compact subsets of $\operatorname{Re}p>-1/\beta$ the bounds are uniform in $p$, since $A,B$ can be chosen using the suprema above and the left hand side of \eqref{eq:hg:denominator:bound} has a positive minimum.
The nonnegative monomial coefficients of Jack polynomials for $\kappa>0$ (see e.g., \cite[Theorem 1.1]{KS97}) imply $|P_\lambda^{(\kappa)}(\mathbf u)|\leq U^{|\lambda|}P_\lambda^{(\kappa)}(1^m)$.
Consequently the sum of absolute values is bounded by
\begin{equation}
\label{eq:hg:majorant}
C\sum_{n=0}^{\infty}(1+n)^s(\delta U)^n
\sum_{|\lambda|=n}
\frac{\kappa^n[A]_\lambda^{(\kappa)}}{h'_\lambda(\kappa)}
P_\lambda^{(\kappa)}(1^m)
=C\sum_{n=0}^{\infty}(1+n)^s\frac{(mA)_n}{n!}(\delta U)^n<\infty.
\end{equation}
The first equality follows from the degree-$n$ part of the Jack binomial theorem ${}_1F_0^{(\kappa)}(A;t^{[m]})=(1-t)^{-mA}$ (See \cite[Eq. (12.133)]{Fo10}). Making a formal power series expansion in $t$ and comparing the coefficients of $t^n$ yields
$$
\sum_{\substack{|\lambda|=n\\\ell(\lambda)\le m}}
\frac{\kappa^n[A]_\lambda^{(\kappa)}}{h'_\lambda(\kappa)}
P_\lambda^{(\kappa)}(1^m)
=\frac{(mA)_n}{n!}.
$$ 
Therefore, the defining series of the hypergeometric function converges absolutely and uniformly on the chosen polydisc, which ensures the joint holomorphy of $H_k(h;\mathbf x)$ in $h$ and $\mathbf x$. The same argument applies to any finite number of coordinate derivatives. 
\end{proof}

\begin{theorem}
\label{thm:hg:even:expansion}
Under \eqref{eq:hg:assumptions}, fix a sign vector $\boldsymbol\sigma$ and a compact set $K\subset\{\mathbf x\in\mathbb R^k:\sigma_jx_j\geq0\}$. For every nonnegative integer $L$ there are functions $\mathcal R_{k,j,\beta}$, independent of $N$, such that the scaled correlations have the uniform $N \to \infty$ expansion
\begin{equation}
\label{eq:hg:even:expansion}
\mathcal R_{k,N}(\mathbf x)
=\sum_{j=0}^{L}M^{-2j}\mathcal R_{k,j,\beta}(\mathbf x)
 +W_{\boldsymbol\sigma}(\mathbf x)O_{K,L,\beta,k,p,q}(M^{-2L-2}).
\end{equation}
The estimate is understood after division by $W_{\boldsymbol\sigma}$, with analytic extension to collisions $x_j=x_\ell$ and $x_j=0$. The remainder is uniform on $K$ and may depend on $K,L,\beta,k,p,q$.
\end{theorem}
\begin{proof}

By \Cref{lem:hg:convergence} and \Cref{lem:hg:reflection}, $H_k$ has an even convergent Taylor series on the required local disks. The sine factor $\mathcal S_k$ is also even and holomorphic there. The asymptotic expansion of $\mathcal G_k$ is even by \Cref{lem:hg:gamma:asymptotics}. The asymptotic expansion \eqref{eq:hg:even:expansion} then follows from the factorization \eqref{eq:hg:factorization}, upon noting that the product of an even convergent series and an even asymptotic series is again an even asymptotic series.
\end{proof}
As $h\to0$, \eqref{eq:hg:removable:terms} equals $(-1)^{|\lambda|}$, so the convergent hypergeometric series becomes the confluent series at $-2i\mathbf x$, and one gets the leading term
\begin{equation}
\begin{aligned}
\label{eq:hg:leading:correlation}
\mathcal R_{k,0,\beta}(\mathbf x)
={}&\mathcal A_kW_{\boldsymbol\sigma}(\mathbf x)H_{k,0,\beta}(\mathbf x),\\
H_{k,0,\beta}(\mathbf x)
={}&e^{i\beta\sum_jx_j}
\prescript{}{1}{F}_1^{(\kappa)}\left(p+k-\frac{iq}{\kappa};2p+2k;
\big((-2ix_1)^{[\beta]},\ldots,(-2ix_k)^{[\beta]}\big)\right),
\end{aligned}
\end{equation}
which agrees with the limiting correlation obtained in \cite[Corollary 3.5, Eqs. (3.10)-(3.11)]{Liu14} with parameters $b=\kappa p-iq$, $\rho=1/2$ and $y_j=x_j$. 
It is possible to compute the corrections $\mathcal R_{k,j,\beta}(\mathbf x)$ via direct expansion. Write
\begin{equation}
\label{eq:hg:coefficient:series}
H_k(h;\mathbf x)=\sum_{j\geq0}h^{2j}H_{k,j,\beta}(\mathbf x),
\qquad
\log(\mathcal G_k(h)\mathcal S_k(h;\mathbf x))
\sim\sum_{j\geq1}h^{2j}\ell_{k,j}(\mathbf x).
\end{equation}
The first two logarithmic coefficients are
\begin{equation}
\label{eq:hg:log:coefficients}
\ell_{k,1}=g_{k,2}-\frac{\beta p}{6}\sum_jx_j^2
-\frac\beta6\sum_{j<\ell}(x_\ell-x_j)^2,\quad
\ell_{k,2}=g_{k,4}-\frac{\beta p}{180}\sum_jx_j^4
-\frac\beta{180}\sum_{j<\ell}(x_\ell-x_j)^4.
\end{equation}
If $\exp(\sum_{j\geq1}\ell_{k,j}t^j)=\sum_{j\geq0}E_{k,j}t^j$ formally, then
\begin{equation}
\label{eq:hg:coefficient:recursion}
E_{k,0}=1,\qquad
E_{k,n}=\frac1n\sum_{j=1}^n j\ell_{k,j}E_{k,n-j},\qquad
\mathcal R_{k,n,\beta}
=\mathcal A_kW_{\boldsymbol\sigma}
\sum_{j=0}^{n}E_{k,j}H_{k,n-j,\beta}.
\end{equation}
In particular,
\begin{equation}
\begin{aligned}
\label{eq:hg:first:two:coefficients}
\frac{\mathcal R_{k,1,\beta}}{\mathcal A_kW_{\boldsymbol\sigma}}
&=H_{k,1,\beta}+\ell_{k,1}H_{k,0,\beta},\\
\frac{\mathcal R_{k,2,\beta}}{\mathcal A_kW_{\boldsymbol\sigma}}
&=H_{k,2,\beta}+\ell_{k,1}H_{k,1,\beta}
+\left(\ell_{k,2}+\frac12\ell_{k,1}^2\right)H_{k,0,\beta}.
\end{aligned}
\end{equation}
The coefficients $H_{k,j,\beta}=\partial_h^{2j}H_k(0;\mathbf x)/(2j)!$ can be computed by expanding \eqref{eq:hg:removable:terms} and $P_\lambda^{(\kappa)}(\mathbf u)$. However, we do not pursue this line. Instead, we make use of an integral representation of the density $\mathcal R_{1,N}(x)$ and provide an alternative integration by parts argument, which moreover reveals the differential relation between the first density correction and the leading term, extending the formula for the circular ensemble derived in
\cite{FS26}.
\subsection{The first density correction}
\label{loc:hypergeometric_expansion_at_the_singular_point.the_first_density_correction}
We now specialise to $k=1$ and consider the eigenvalue density $\mathcal R_{1,N}(x)$. To analyse the large $M$ expansion of $\mathcal R_{1,N}(x)$ in the even $\beta$ case, advantage can be taken of the dual integral representation of the hypergeometric function (as shown in \cite{FS26}). For even $\beta$, with proper choice of parameters, the formula \cite[Eq. (13.12)]{Fo10} gives the integral representation
\begin{equation}
\label{eq:hg:euler:selberg}
\prescript{}{2}{F}_1^{(\kappa)}(a,b;c;z^{[\beta]})
=\frac1{S_{\beta}(A,B,\gamma)}\int_{[0,1]^{\beta}}
\prod_j(1-zu_j)^{-a}u_j^{A-1}(1-u_j)^{B-1}
\prod_{j<\ell}|u_j-u_\ell|^{2\gamma}\,d\mathbf u,
\end{equation}
where
\begin{equation*}
A=b-\frac{\beta-1}{\kappa},\quad
B=c-b-\frac{\beta-1}{\kappa},\quad \gamma=\frac{1}{\kappa}=\frac{2}{\beta},
\end{equation*}
and $S_{\beta}(A,B,\gamma)$ is the corresponding Selberg integral with the $(1-zu_j)^{-a}$ factors omitted. 
Note that for 
\eqref{eq:hg:euler:selberg} to be well defined we require Re$(A) > 0$,
Re$(B)>0$.
Specialising \eqref{eq:hg:factorization} to the one point function $\mathcal R_{1,N}(x)$, the hypergeometric function part in $H_1(h;x)$ is given by the above formula with the parameters $a=p+1-h^{-1}=1-N$, $b=p+1-i\gamma q$, $c=2p+2$, and $z=1-e^{-2ixh}$. As a result, the weight exponents are given by
\begin{equation*}
\begin{aligned}
A&=p+1-i\gamma q-(\beta-1)\gamma
=p-1+\gamma-i\gamma q:=\alpha_-,\\
B&=p+1+i\gamma q-(\beta-1)\gamma
=p-1+\gamma+i\gamma q:=\alpha_+.
\end{aligned}
\end{equation*}
For later convenience, we make a change of variable $v_j=2u_j-1$ for the multiple integral. Then we have the identity
\begin{equation*}
1-(1-e^{-2ixh})u_j
=e^{-ixh}\bigl(\cos(xh)-iv_j\sin(xh)\bigr),
\end{equation*}
which gives the $M$-dependent factor in $H_1(h;x)$ as
\begin{equation}
\label{eq:hg:centered:integrand}
e^{-2qxh}\prod_{j=1}^{\beta}
\bigl(\cos(xh)-iv_j\sin(xh)\bigr)^{h^{-1}-p-1}.
\end{equation}
Combining this integral representation of $H_1(h;x)$ with \eqref{eq:hg:factorization} gives the full finite-$N$ scaled density. For $p>1-\gamma$ and $0<x<\pi M$, we have
\begin{equation}
\begin{aligned}
\label{eq:hg:scaled:density:selberg}
&\mathcal R_{1,N}(x)
=\frac{\mathcal A_{\beta,p,q}}{\mathcal Z}
\frac{\Gamma(\kappa(N+2p)+1)}
{\Gamma(\kappa N)(\kappa M)^{\beta p+1}}
\bigl[M\sin(x/M)\bigr]^{\beta p}e^{-2qx/M}\\
&\qquad \times\int_{[-1,1]^{\beta}}
\prod_{j=1}^{\beta}\left[
\bigl(\cos(x/M)-iv_j\sin(x/M)\bigr)^{N-1}
(1+v_j)^{\alpha_--1}(1-v_j)^{\alpha_+-1}
\right]\prod_{j<\ell}|v_j-v_\ell|^{2\gamma}\,d\mathbf v.
\end{aligned}
\end{equation}
Here $\mathcal Z=2^{2\beta p-\beta+2}S_{\beta}(\alpha_{-},\alpha_{+},\gamma)$ is the normalisation factor in \eqref{eq:hg:euler:selberg} after change of variable, which can be evaluated as \cite[Eq. (4.3)]{Fo10}
\begin{equation}
\label{eq:hg:centered:selberg:normalization}
\mathcal Z
=2^{2\beta p-\beta+2}
\prod_{j=1}^{\beta}
\frac{\Gamma(p-1+j\gamma-i\gamma q)\Gamma(p-1+j\gamma+i\gamma q)
\Gamma(1+j\gamma)}
{\Gamma(2p+j\gamma)\Gamma(1+\gamma)}.
\end{equation}
The constant $\mathcal A_{\beta,p,q}$ is the specialisation of $e^{\pi q} \mathcal A_k$ in \eqref{eq:hg:three:factors} to $k=1$, which is given by
\begin{equation}
\mathcal A_{\beta,p,q}
=\frac{2^{\beta p}\kappa^{\beta p}e^{\pi q}\Gamma(1+\kappa)
\Gamma(\kappa p+1+iq)\Gamma(\kappa p+1-iq)}
{\pi\Gamma(\beta p+1)\Gamma(\beta p+\kappa+1)}.
\end{equation}
As shown in \eqref{eq:hg:leading:correlation}, for $x>0$, $\mathcal R_{1,N}(x)$ has a well defined $N\to\infty$ limit given by (see also \cite[equation (3.33)]{FLT21})
\begin{equation}
\begin{aligned}
\label{eq:hg:leading:density}
\mathcal R_{1,0,\beta}(x) =\mathcal A_{\beta,p,q}x^{\beta p}e^{i\beta x}
\prescript{}{1}{F}_1^{(\kappa)}(p+1-i\gamma q;2p+2;(-2ix)^{[\beta]}).
\end{aligned}
\end{equation}
With Re$(\alpha_\pm)>0$,
for a polynomial $f$ in $\mathbf v=(v_1,\ldots,v_{\beta})$ let
\begin{equation}
\label{eq:hg:selberg:functional}
\mathcal I_x[f]=\frac1{\mathcal Z}
\int_{[-1,1]^{\beta}}f(\mathbf v)e^{-ix\sum_jv_j}
\prod_j(1+v_j)^{\alpha_--1}(1-v_j)^{\alpha_+-1}
\prod_{j<\ell}|v_j-v_\ell|^{2\gamma}\,d\mathbf v.
\end{equation}
In particular, we have $\mathcal I_0[1]=1$, and the limiting density can be written as 
\begin{equation}\label{3.31a}
  \mathcal R_{1,0,\beta}(x)=\mathcal A_{\beta,p,q}x^{\beta p}\mathcal I_x[1],
\end{equation}
which is well defined for $p > 1 - \gamma$ as required for the convergence of the integral.
Beyond the limit law, we have the following theorem for the leading $M^{-2}$ correction.
\begin{theorem}
\label{thm:hg:density:correction}
For fixed positive even $\beta$, real $q$, and $p>-1/\beta$, the scaled density for the circular Jacobi $\beta$ ensemble has the expansion, uniformly on each bounded closed one-sided interval $K$ in the weighted sense of \Cref{thm:hg:even:expansion},
\begin{equation*}
\mathcal R_{1,N}(x)= \mathcal R_{1,0,\beta}(x)+M^{-2}
\mathcal R_{1,1,\beta}(x)
+|x|^{\beta p}O_{K,\beta,p,q}(M^{-4}),
\end{equation*}
where the first correction is given by
\begin{equation}
\label{eq:hg:density:correction}
{\begin{aligned}
\mathcal R_{1,1,\beta}(x) = {d \over d x} \mathcal P_1^{(p,q)}
\mathcal R_{1,0,\beta}(x), \quad
\mathcal P_1^{(p,q)}:= 
-\frac1{6\beta}\frac{d}{dx}x^2
-\frac{(p-1)(p+2/\beta)}6 x
-\frac q{3\beta}x^2.
\end{aligned}}
\end{equation}
Equivalently, with $\gamma = 2/\beta$, $a=p(p+\gamma-1)$,
\begin{equation}
\label{eq:hg:density:correction:expanded}
\mathcal R_{1,1,\beta}(x)
=-\frac{a+2\gamma qx}{6} \mathcal R_{1,0,\beta}(x)
-\frac{x(a+\gamma+\gamma qx)}6 \mathcal R_{1,0,\beta}'(x)
-\frac{\gamma x^2}{12}\mathcal R_{1,0,\beta}''(x).
\end{equation}
\end{theorem}
\begin{proof}

The existence of the expansion follows directly from \Cref{thm:hg:even:expansion}, so we focus on the calculation of the first correction.
We begin by considering  the expansion of the multiple integral. With $S_r=\sum_{j=1}^{\beta}v_j^r$, Taylor expanding at $h= 0$ gives
\begin{equation*}
e^{-2qxh}\prod_j\bigl(\cos(xh)-iv_j\sin(xh)\bigr)^{h^{-1}-p-1}
=e^{-ixS_1}\left[1+hT_1+h^2\left(T_2+\frac12T_1^2\right)+O(h^3)\right],
\end{equation*}
where
\begin{equation}
\label{eq:hg:integrand:coefficients}
T_1=i(p+1)xS_1+\frac{x^2}{2}(S_2-\beta)-2qx,
\qquad
T_2=-\frac{(p+1)x^2}{2}(S_2-\beta)+\frac{ix^3}{3}(S_3-S_1).
\end{equation}
We first make the assumption $p>1-\gamma$ to ensure $\operatorname{Re}\alpha_\pm>0$, and the endpoint factors satisfy
\begin{equation*}
(1-v_j^2)(1+v_j)^{\alpha_--1}(1-v_j)^{\alpha_+-1}
=(1+v_j)^{\alpha_-}(1-v_j)^{\alpha_+}\longrightarrow0,
\qquad v_j\longrightarrow\pm1.
\end{equation*}
Analytic continuation in $p$ then allows an extension to $p>-1/\beta$.
For a symmetric polynomial $f$, integration by parts therefore gives
\begin{equation*}
\begin{aligned}
0={}&\frac1{\mathcal Z}\int_{[-1,1]^{\beta}}
\sum_{j=1}^{\beta}\partial_{v_j}\Bigg[
(1-v_j^2)f(\mathbf v)e^{-ix\sum_\ell v_\ell}\\
&\qquad\times\prod_\ell(1+v_\ell)^{\alpha_--1}(1-v_\ell)^{\alpha_+-1}
\prod_{\ell<r}|v_\ell-v_r|^{2\gamma}\Bigg]\,d\mathbf v.
\end{aligned}
\end{equation*}
Expanding the derivatives, using $\partial_{v_j}\log\prod_{\ell<r}|v_\ell-v_r|^{2\gamma}=2\gamma\sum_{\ell\ne j}(v_j-v_\ell)^{-1}$ away from collisions, gives
\begin{equation*}
\begin{aligned}
0={}&\mathcal I_x\left[\sum_j(1-v_j^2)\partial_{v_j}f\right]+2\gamma\mathcal I_x\left[f\sum_{j\ne\ell}
\frac{1-v_j^2}{v_j-v_\ell}\right]\\
&+\mathcal I_x\left[f\sum_j\Bigl\{
-ix(1-v_j^2)
+\alpha_-(1-v_j)-\alpha_+(1+v_j)
\Bigr\}\right].
\end{aligned}
\end{equation*}
The paired interaction terms can be simplified using the identity
\begin{equation*}
\begin{aligned}
\sum_{j\ne\ell}\frac{1-v_j^2}{v_j-v_\ell}
=\sum_{j<\ell}\frac{(1-v_j^2)-(1-v_\ell^2)}{v_j-v_\ell}=-\sum_{j<\ell}(v_j+v_\ell)=-(\beta-1)S_1.
\end{aligned}
\end{equation*}
Substituting the parameters gives the simplified equation
\begin{equation}
\begin{aligned}
\label{eq:hg:ward:one}
\mathcal I_x\!\left[f\bigl(-4iq-2(p+1)S_1+ix(S_2-\beta)\bigr)\right]
+\mathcal I_x\!\left[\sum_j(1-v_j^2)\partial_{v_j}f\right]=0.
\end{aligned}
\end{equation}
Multiplying \eqref{eq:hg:ward:one} by $x/(2i)$ and using the definition of $T_1$ gives
\begin{equation*}
\mathcal I_x[fT_1]
=-\frac{x}{2i}\mathcal I_x\!\left[\sum_j(1-v_j^2)\partial_{v_j}f\right].
\end{equation*}
Setting $f=1$ gives $\mathcal I_x[T_1]=0$, while $f=T_1$ gives
\begin{equation}
\label{eq:hg:square:insertion}
\mathcal I_x[T_1^2]
=\frac{(p+1)x^2}{2}\mathcal I_x[S_2-\beta]
-\frac{ix^3}{2}\mathcal I_x[S_3-S_1].
\end{equation}
A similar calculation using $v_j(1-v_j^2)$ instead of $(1-v_{j}^{2})$ in \eqref{eq:hg:ward:one} gives
\begin{equation}
\label{eq:hg:ward:two}
ix\mathcal I_x[S_3-S_1]
=-\beta(3-\gamma)\mathcal I_x[1]+2i\gamma q\mathcal I_x[S_1]
+(2p+3-\gamma)\mathcal I_x[S_2]+\gamma\mathcal I_x[S_1^2],
\end{equation}
where to reduce the paired interaction term, use is made of the identity
\begin{equation*}
\frac{v_i(1-v_i^2)-v_j(1-v_j^2)}{v_i-v_j}
=1-v_i^2-v_iv_j-v_j^2.
\end{equation*}
All moments in these identities now reduce to $\mathcal I_x[1]$ and its first two derivatives. Differentiation of $\mathcal I_x[1]$ gives the relations
\begin{equation}
\begin{aligned}
\label{eq:hg:moment:reduction}
\mathcal I_x[S_1]=i\frac{d}{dx}\mathcal I_x[1],\quad \mathcal I_x[S_1^2]=-\frac{d^2}{dx^2}\mathcal I_x[1].
\end{aligned}
\end{equation}
Taking $f=1$ in \eqref{eq:hg:ward:one}  gives
\begin{equation}\label{eq:I-S2-beta}
x\mathcal I_x[S_2-\beta]=4q\mathcal I_x[1]+2(p+1)\frac{d}{dx}\mathcal I_x[1].
\end{equation}
From \eqref{eq:hg:square:insertion} and \eqref{eq:hg:integrand:coefficients}, one has
\begin{equation*}
\mathcal I_x\!\left[T_2+\frac12T_1^2\right]
=-\frac{(p+1)x^2}{4}\mathcal I_x[S_2-\beta]
+\frac{ix^3}{12}\mathcal I_x[S_3-S_1].
\end{equation*}
Substitution of \eqref{eq:hg:ward:two} and \eqref{eq:I-S2-beta} gives the coefficient of $h^2$ in the integral factor:
\begin{align}
\label{eq:hg:integral:correction}
\mathcal I_x\!\left[T_2+\frac12T_1^2\right]
=& \left(\frac{\beta p x^2}{6}-\frac{q(p+\gamma)x}{3}\right)\mathcal I_x[1]
-\left(\frac{(p+1)(p+\gamma)x}{6}+\frac{\gamma qx^2}{6}\right)\frac{d}{dx}\mathcal I_x[1] \nonumber \\
& \qquad
-\frac{\gamma x^2}{12}\frac{d^2}{dx^2}\mathcal I_x[1].
\end{align}
Now for the remaining scalar factor, Taylor expansion shows
\begin{equation}
\label{eq:hg:density:scalar}
\mathcal G_1(h)\mathcal S_1(h;x)
=1+h^2\left(g_{1,2}-\frac{\beta p x^2}{6}\right)+O(h^4),
\qquad
g_{1,2}=-\frac{p(p+\gamma)(2p+\gamma)}{6\gamma}.
\end{equation}
Thus the full density correction on $x>0$ is
\begin{equation*}
\mathcal R_{1,1,\beta}(x) =\mathcal A_{\beta,p,q}x^{\beta p}
\left[\mathcal I_x\!\left[T_2+\frac12T_1^2\right]+\left(g_{1,2}-\frac{\beta p x^2}{6}\right)\mathcal I_x[1]\right].
\end{equation*}
Substitution of \eqref{eq:hg:integral:correction} cancels the $\beta p x^2\mathcal I_x[1]/6$ term. Using $R_{1,0,\beta}=\mathcal A_{\beta,p,q}x^{\beta p}\mathcal I_x[1]$ and $\beta\gamma=2$ then gives \eqref{eq:hg:density:correction:expanded}.
Finally, the formula extends to $x<0$ through the finite $N$ reflection $\mathcal R_{1,N}(-x)\big|_{q\to -q}= \mathcal R_{1,N}(x)$. 
\end{proof}

According to working first noted in \cite{Bo25}
(see the Introduction in \cite{FRS26} for a summary), upon the assumption that the first correction in \eqref{3.26S} is related to the limit law via a first order differential operator independent of $\xi$, the differential relation \eqref{eq:hg:density:correction} can be used to deduce its explicit form. Comparing the coefficients of $\xi$ in \eqref{3.49} relates this operator to the density correction in \eqref{eq:hg:density:correction}. Integrating the density correction once gives $\mathcal P_1^{(p,q)}\mathcal R_{1,0,\beta}$ at the upper endpoint. The lower boundary term vanishes since $\mathcal P_1^{(p,q)}\mathcal R_{1,0,\beta}(x)=O(x^{1+\beta p})$ as $x\downarrow0$.
In the unit spacing scale of \eqref{3.49} we have $x=\pi X$, so that $x^2\partial_x=\pi X^2\partial_X$. Reversing the order of the two operators in this scale leads to
\begin{equation}\label{3.DI}
\begin{aligned}
&\tilde{\mathcal E}_{1,\beta}^{(p,q)}((0,X);\xi)
 =\widetilde{\mathcal P}_1^{(p,q)}\frac{d}{dX}
 \tilde{\mathcal E}_{0,\beta}^{(p,q)}((0,X);\xi),\\
&\widetilde{\mathcal P}_1^{(p,q)}
 :=-\frac1{6\beta}\frac{d}{dX}X^2
 -\frac{(p-1)(p+2/\beta)}6 X -\frac{\pi q}{3\beta}X^2.
\end{aligned}
\end{equation}
This reduces to \eqref{2.DI} for $(p,q)=(0,0)$ and to \eqref{2.DIs} for $(p,q)=(1,0)$.
Although not undertaken as part of the present study,
one expects that a proof of \eqref{3.DI} can be obtained in the case $\beta = 2$ by using one of the two special features that are then present --- a Fredholm determinant form
\cite[Ch.~9]{Fo10},
or a $\sigma$-Painlev\'e VI characterisation
\cite{FW04}, \cite[Ch.~8]{Fo10}. These approaches have been shown to provide proofs for similar $\beta =2$ gap probability generating function differential relations
\cite{Bo24}, \cite[Appendix C]{FRS26}; in fact it was a
$\sigma$-Painlev\'e VI characterisation that has been used in \cite{FS26} to give a proof of \eqref{3.DI} for $\beta =2$ and
$(p,q)=(0,0)$.

Another point relating to $\mathcal P_1^{(p,q)}$ involves a scaled limit from the circular Jacobi to the Laguerre $\beta$ ensemble.
Set $q=\beta Q/2$, $p=a/2$ with $a>-2/\beta$, and $\theta_l=u_l/Q$. For fixed $N$, as $Q\to\infty$ the limiting joint density is that of the Laguerre ensemble with weight $u^{a\beta/2}e^{-\beta u/2}\mathbbm 1_{u>0}$ \cite[Eq.~(1.3)]{Liu14}. The hard edge variable in \eqref{1.7L} is then $y=4(N+a/2)u=8Qx$, since $\theta=2x/M$ and $M=N+a/2$.
Under this change of variables the operator in \eqref{eq:hg:density:correction} becomes
\begin{equation}\label{3.DJ}
\begin{aligned}
&\frac{d}{dx}\mathcal P_1^{(a/2,\beta Q/2)}
=\frac{d}{dy}\mathcal P_1^{\rm L,h,\beta},\\
&\mathcal P_1^{\rm L,h,\beta} 
=-\frac1{6\beta}\frac{d}{dy}y^2
 -\frac{(a-2)(a+4/\beta)}{24}\,y-\frac{y^2}{48} .
\end{aligned}
\end{equation}
This is in agreement with the calculation of $P_1^{\rm L,h,\beta}$
in the cases $\beta =2$ and $\beta =1$ obtained directly
in \cite[Eq.~(4.39) $\beta = 2$; Eq.~(5.35) $\beta = 1$ with $x \mapsto x/2$, $a \mapsto a + 1$]{FRS26}. 
It is consistent too with the general $\beta > 0$ simple exact result
$\tilde{\mathcal E}_{1,\beta}^{\rm L,h}((0,x);\xi) |_{\xi =1} =0$, $\tilde{\mathcal E}_{0,\beta}^{\rm L,h}((0,x);\xi) |_{\xi =1} = e^{-\beta x/8}$ \cite{Fo93}.
Replacing $a$ by
$a+1-2/\beta$, as is motivated by the Wishart matrix viewpoint of the Laguerre ensemble (see \cite[Eq.~(3.16)]{Fo10}),
one observes that \eqref{3.DJ} becomes even in this shifted $a$.
Another point to note is that the optimal expansion variable $M=N+p$ for the circular Jacobi $\beta$ ensemble
with $p$ replaced by $a/2$ is consistent with the optimal expansion variable $N_{\rm h}' = N + a/2$ as  known for the Laguerre $\beta$ ensemble with weight
$x^{\beta a/2} e^{-\beta x/2} \mathbbm 1_{x > 0}$ \cite{FT19}.

\begin{remark}\label{R3.8} ${}$ \\
  1.~Let $\mathcal E_k=k+\sum_i x_i\partial_{x_i}$ be the dilation operator on $k$-point densities, with the property $s^{\mathcal E_k}f(\mathbf x)=s^k f(s\mathbf x)$. Let $A_{k,j}$ denote the coefficients of the asymptotic expansion with unshifted scaling variable $N$ instead of $M$, i.e.
\begin{equation}
\left(\frac2N\right)^k\rho_{(k),N}^{(p,q)}\left(\frac{2\mathbf x}{N}\right)
\sim\sum_{j\geq0}N^{-j}A_{k,j}(\mathbf x).
\end{equation}
Exact rescaling gives, asymptotically to any fixed order
\begin{equation}
\label{eq:hg:unshifted:rescaling}
\left(\frac2N\right)^k\rho_{(k),N}^{(p,q)}\left(\frac{2\mathbf x}{N}\right)
\sim\sum_{j\geq0}N^{-2j}(1+p/N)^{\mathcal E_k-2j}\mathcal R_{k,j,\beta}(\mathbf x).
\end{equation}
Comparing coefficients of $N^{-n}$ in the two expansions gives
\begin{equation}
\begin{aligned}
\label{eq:hg:unshifted:coefficients}
&A_{k,1}=p\mathcal E_k\mathcal R_{k,0,\beta},\quad
A_{k,2}=\mathcal R_{k,1,\beta}+\frac{p^2}{2}\mathcal E_k(\mathcal E_k-1)\mathcal R_{k,0,\beta},\\
&A_{k,3}=p(\mathcal E_k-2)\mathcal R_{k,1,\beta}
+\frac{p^3}{6}\mathcal E_k(\mathcal E_k-1)(\mathcal E_k-2)\mathcal R_{k,0,\beta}.
\end{aligned}
\end{equation}
In general, we have the relation $A_{k,j}=\sum_{2\ell\leq j}p^{j-2\ell}\binom{\mathcal E_k-2\ell}{j-2\ell}\mathcal R_{k,\ell,\beta}$. Thus every odd coefficient in the unshifted expansion is determined by even shifted coefficients of lower order. At $k=1$, the first equality gives the density correction identified in \cite[Proposition 1.3]{FLT21}. \\
2.~Let us write $p = 2 \tilde{p}/\beta$ and set $q=0$ so that the weight in \eqref{1.5} reads 
$|1-e^{i\theta}|^{2 \tilde{p}}
\mathbbm 1_{0 \le \theta < 2 \pi}$. It turns out that for $\tilde{p} \in \mathbb Z_{>0}$ it is possible to carry out a large $N$ analysis of $\rho_{(1),N}^{(2 \tilde{p}/\beta,0)}(\theta)$ for general $\beta > 0$;
see Appendix A.
\end{remark}

\section{Functional properties of the density expansion for $\beta =1,2$ and 4}

We now turn our attention to the analogue of a known property of the Laguerre ensemble hard edge scaled density when expanded in powers of $(N_{\rm h}')^{-2}$, namely for $\beta = 1,2$ and 4
the appearance of a transcendental basis underlying the functional form at each order; recall the text of the paragraph including \eqref{1.7L}.

\subsection{$\beta = 2$}
A special property of all the classical ensembles with $\beta =2$ is that they specify a determinantal point process, with all correlations then determined by a single kernel function. For $(p,q) = (0,0)$ and $(p,q)=(1,0)$, this and some of its consequences in relation to expansions in $M^{-2}$ were considered in \S \ref{S2.1}. 

For general $(p,q)$ the limit law of the scaling of the kernel consistent with
\eqref{eq:hg:scaling} is known from earlier
studies --- \cite{NS93} for $q=0$ and \cite{BO01},
\cite{FLT21}, \cite[Eq.~(2.4)]{FS23} generally. In comparing with the latter formula one must reverse the sign of $q$ and use $X=\pi x$, $Y=\pi y$ to pass from unit spacing to the scale of \eqref{eq:hg:scaling}. 
Thus we have (with $X,Y > 0$ for convenience)
\begin{multline}\label{4.A1}
K_\infty^{(p,q)}(X,Y) := \lim_{M \to \infty} {2  \over M}
K_N^{(p,q)}\Big ({2  X \over M},{2  Y \over M} \Big )
\\ = k_{p,q} e^{-i(X+Y) + q \pi} {(XY)^p \over X - Y}
\Big ( X C^{(p,q,1)}(X) C^{(p,q,0)}(Y) - (X \leftrightarrow Y) \Big ).
\end{multline}
Here
\begin{equation}\label{4.A2}
k_{p,q} = {2^{2p} | \Gamma(p+1-iq) |^2 \over \pi\Gamma(2p+2) \Gamma(2p+1)}, \qquad C^{(p,q,s)}(u) =
{}_1 F_1(p+s+iq;2p+2s;2i u).
\end{equation}
In the special case $q=0$ this simplifies to a form expressible in terms of Bessel functions \cite{NS93}
\begin{equation}\label{4.A3}
K_\infty^{(p,0)}(X,Y) =
(XY)^{1/2} {J_{p+1/2}(X) J_{p-1/2}(Y) - J_{p-1/2}(X) J_{p+1/2}(Y) \over 2 (X - Y)}.
\end{equation}

The limiting scaled density $\mathcal R_{1,0,\beta=2}(X)$
is obtained from \eqref{4.A1} and \eqref{4.A3} by taking the limit $Y \to X$. In particular, in relation to \eqref{4.A3} we know from \cite[Eq.~(7.49) with $\rho = 1/\pi$]{Fo10}
\begin{equation}\label{4.A4}
{\mathcal R}_{1,0,\beta=2}(X) \Big |_{q=0} =
{1 \over 2}\Big ( v_1(X) + v_2(X) \Big ) - p v_3(X),
\end{equation}
where
\begin{equation}\label{4.A5}
v_1(X) := X (J_{p-1/2}(X))^2, \quad
v_2(X) := X (J_{p+1/2}(X))^2, \quad
v_3(X) := J_{p-1/2}(X) J_{p+1/2}(X).
\end{equation}
Properties of Bessel functions reveal that the action of the
operator $\mathcal D_X :=  {d \over d X}X$ on any one of these functions gives a function in their span, with coefficients that are no higher than quadratic polynomials in $X$.

\begin{proposition}\label{P4.1}
    We have
\begin{align}\label{4.A6}
&\mathcal D_X v_1(X) = (1 + 2p) v_1(X) - 2X^2 v_3(X), \quad
\mathcal D_X v_2(X) = (1 - 2p) v_2(X) + 2 X^2 v_3(X), 
\nonumber \\
&\mathcal D_X v_3(X) = v_1(X) - v_2(X).
\end{align}
    \end{proposition}

 Rewriting \eqref{eq:hg:density:correction}   we have
 for $q=0$
\begin{equation}\label{4.C5}
\mathcal R_{1,1,\beta}(x) = \bigg (
- {1 \over 6 \beta} \mathcal D_x^2 - {(p^2 + (-1+2/\beta) p - 1/\beta) \over 6} \mathcal D_x \bigg )
\mathcal R_{1,0,\beta}(x).
\end{equation}
    In the case $\beta = 2$, substituting \eqref{4.A4} on the right hand side and applying Proposition \ref{P4.1} gives
    $\mathcal R_{1,1,\beta=2}(x)$ as  a linear combination of 
    $v_1(x)$ and $v_2(x)$ with scalar coefficients.

\begin{proposition}\label{P4.1a}
    For $q=0$ we have
\begin{equation}\label{4.C5a}
\mathcal R_{1,1,\beta=2}(x) = - {p \over 12}
\Big ( (1+p)  v_1(x) + (-1+p) v_2(x) \Big ).
\end{equation}
\end{proposition}

\begin{remark} ${}$ \\
1.~One sees immediately that this vanishes for $p=0$ as it must, since the density in this case is a constant with no corrections in a $1/N$ expansion. Also, setting $p=1$ and expressing the Bessel functions in trigonometric form, consistency with the first correction in \eqref{2.1c} is obtained. \\
2.~We know from \cite[\S 3.1.2]{FR21} that the limiting density
$\mathcal R_{1,0,\beta=2}(x)$ in the case $q=0$ satisfies a third order 
linear differential equation
\begin{equation}\label{4.C5e}
\mathcal A_{x,p}^{(0)} \mathcal R_{1,0,\beta=2}(x) |_{q=0} = 0, \quad
\mathcal A_{x,p}^{(0)} := x^{3} {d^3 \over d x^3} + 4 x^2 
{d^2 \over dx^2} + x(2 - 4p^2 + 4 x^2) {d \over dx} -
{4 p^2 }.
\end{equation}
With reference to the right hand side of \eqref{eq:hg:density:correction}, define the operator
$\mathcal U_{x,p} := {d \over dx} \mathcal P_1^{(p,q)} |_{q=0,\beta = 2}$. One calculates for the commutator
\begin{equation}\label{4.C5f}
[\mathcal A_{x,p}^{(0)}, \mathcal U_{x,p} ] =\mathcal A_{x,p}^{(1)}, \quad 
\mathcal A_{x,p}^{(1)}:= \frac{4}{3}x^4 \frac{d^2}{dx^2} + \frac{2}{3}x^3\left(2p^2 + 5\right) \frac{d}{dx}.
 \end{equation}
 Acting on $ \mathcal R_{1,0,\beta=2}(x) |_{q=0}$ with the commutator identity, making use of both \eqref{4.C5e} and
 \eqref{eq:hg:density:correction} shows
 \begin{equation}\label{4.C5g}
 \mathcal A_{x,p}^{(0)} \mathcal R_{1,1,\beta=2}(x) |_{q=0} =
 \mathcal A_{x,p}^{(1)} \mathcal R_{1,0,\beta=2}(x) |_{q=0}.
  \end{equation} 
  With $\mathcal R_{1,0,\beta=2}(x) |_{q=0}$ known, this can be viewed as an inhomogeneous differential equation satisfied by
  $\mathcal R_{1,1,\beta=2}(x) |_{q=0}$. Such inhomogeneous differential equations, 
  for all terms in the optimal asymptotic expansions of soft edge density expansions for classical $\beta=2$ 
  Gaussian and Laguerre ensembles, have been deduced in the recent works
  \cite{FRS25,FRS26}. In the latter of these, the optimal expansion of the hard edge scaled density for the $\beta = 2$
  Laguerre ensemble is also considered from this viewpoint, as are the cases $\beta = 1$ and 4. The strategy there does not make use of knowledge of $\mathcal U_{x,p}$ or higher order analogues of \eqref{eq:hg:density:correction}, but rather third order
  ($\beta = 2$) and fifth order ($\beta = 1,4$) linear differential equations satisfied by the finite $N$ density in the classical cases \cite{RF21}.
\end{remark}

We turn our attention now to the case $q \ne 0$. The explicit form of the limit $Y \to X$  of \eqref{4.A1} has been noted in \cite[Eq.~(2.5)]{FS23}. For $p\ne0$ the contiguous identity
\begin{equation*}
p\,{}_1F_1(p+iq;2p;2iX)
=p {}_1F_1(p+1+iq;2p+1;2iX)-\frac{i(p-iq)X}{2p+1}{}_1F_1(p+1+iq;2p+2;2iX)
\end{equation*}
allows us to rewrite the formula in terms of hypergeometric functions
\begin{equation}\label{fg}
\begin{gathered}
f_{p,q}(X)={}_1F_1(p+1+iq;2p+1;2iX),\quad
 g_{p,q}(X)={}_1F_1(p+1+iq;2p+2;2iX).
\end{gathered}
\end{equation}
Evaluating the derivatives therein gives the functional form
\begin{multline}\label{4.10}
\mathcal R_{1,0,\beta=2}(X) = k_{p,q} e^{-2 i X + q \pi {\rm sgn}(X)} X^{2p} \\ \times \Big (
(2 p+1) V_1(X)   +\frac{2 i  (p-i q)}{2
   p+1}  X V_2(X) - 
2 (p+i X)  V_3(X) \Big ),
\end{multline}
where
\begin{equation}\label{4.A8}
V_1(X)=f_{p,q}^2(X),\qquad V_2(X)=g_{p,q}^2(X),\qquad V_3(X)=f_{p,q}(X)g_{p,q}(X).
\end{equation}
Properties of the ${}_1F_1$ functions \eqref{fg} allow for an analogue of
Proposition \ref{P4.1} to be deduced.

\begin{proposition}\label{P4.2}
    We have
\begin{align}\label{4.A9}
& \mathcal D_X V_1(X) = (1 + 4 i X) V_1(X) - {4i (p + i q) 
\over 1 + 2 p } X V_3(X), \nonumber \\
 & \mathcal D_X V_2(X) = -(1+4p)  V_2(X) + 2 (1 + 2p) V_3(X),
\nonumber \\
&\mathcal D_X V_3(X) = (2p+1) V_1(X) 
- {2i(p+iq) \over 2p+1} X V_2(X) - 2 (p - i X) V_3(X).
\end{align}
\end{proposition}
\begin{proof}
The identities follow from 
\begin{equation}\label{eq:functional:beta2:scalar}
f_{p,q}'=2if_{p,q}-\frac{2i(p-iq)}{2p+1}g_{p,q},\qquad
Xg_{p,q}'=(2p+1)(f_{p,q}-g_{p,q})
\end{equation}
together with the product rule.
\end{proof}

Combined with Theorem \ref{thm:hg:density:correction}, these relations can be used to compute 
$\mathcal R_{1,1,\beta=2}(X)$ in terms of $\{V_1(X), V_2(X),
V_3(X) \}$, although the coefficients are relatively lengthy and so we refrain from writing it out.
 Without knowledge of a differential relation linking the
$\mathcal R_{1,j,\beta =2}(X)$ to $\mathcal R_{1,0,\beta =2}(X)$
for $j > 1$,
we can still infer their structure as a span.

\begin{proposition}\label{prop:functional:beta2:allorders}
For $p>-1/2$, real $q$ and every $j\geq0$, the correction
$\mathcal R_{1,j,\beta =2}(X)$, $X>0$, belongs to
\begin{equation}\label{eq:functional:beta2:allorders}
e^{-2iX}X^{2p}\operatorname{span}_{\mathbb C(X)}\{V_1,V_2,V_3\}.
\end{equation}
For $q=0$ this is equivalently the rational span of $v_1,v_2,v_3$.
\end{proposition}

\begin{proof}
First suppose $p>0$. For $\beta=2$ the factor
$|v_1-v_2|^{2\gamma}$ in \eqref{eq:hg:selberg:functional} is
$(v_1-v_2)^2$. At each fixed order in $M^{-1}$, expansion of
\eqref{eq:hg:centered:integrand} therefore reduces the density coefficient
to a finite sum of products of scalar moments
\begin{equation*}
\mu_r(X)=\frac{\int_{-1}^1v^re^{-iXv}(1+v)^{p-1-iq}
(1-v)^{p-1+iq}\,dv}
{\int_{-1}^1(1+v)^{p-1-iq}(1-v)^{p-1+iq}\,dv}
=i^r\mu_0^{(r)}(X).
\end{equation*}
The scalar Euler integral and the contiguous identity above give
\begin{equation*}
\mu_0(X)=e^{-iX}{}_1F_1(p+iq;2p;2iX)
=\frac{e^{-iX}}p\left(pf_{p,q}(X)
-\frac{i(p-iq)X}{2p+1}g_{p,q}(X)\right).
\end{equation*}
By \eqref{eq:functional:beta2:scalar}, all its derivatives belong to
$e^{-iX}\operatorname{span}_{\mathbb C(X)}\{f_{p,q},g_{p,q}\}$.
To include $p=0$, let $L$ be the denominator in the definition of $\mu_r$. The beta integral gives $L=2^{2p-1}\Gamma(p-iq)\Gamma(p+iq)/\Gamma(2p)$. Thus by \eqref{eq:hg:centered:selberg:normalization} each normalised product of moments takes the form
\[
\frac{L^2}{\mathcal Z}\mu_r\mu_s
 =\frac{2p+1}{2(p^2+q^2)}(p\mu_r)(p\mu_s).
\]
The formula for $p\mu_0$ and \eqref{eq:functional:beta2:scalar} express each $p\mu_r$ in the indicated span with coefficients regular at $p=0$ for $X>0$. For $q\ne0$ the normalised products are therefore regular there as well. The remaining scalar factors have coefficients analytic in $p$ for $p>-1/2$. By \Cref{lem:hg:convergence}, the resulting identity for each density coefficient extends by analytic continuation to $-1/2<p<0$ and also to $p=0$ when $q\ne0$, avoiding isolated poles in the complex $p$-plane. For $p=q=0$ rotation invariance gives $\mathcal R_{1,N}=1/\pi$ exactly, and the leading term belongs to the stated span by \eqref{4.10}.
\end{proof}

\subsection{$\beta = 1,4$}

As made explicit in \S \ref{S2.2} in the case $p=q=0$, the correlations for $\beta=1$ and 4 have a Pfaffian form determined by a $2 \times 2$ anti-symmetric correlation kernel. The spectrum singularity scaled limiting form of this correlation kernel was calculated in \cite{FN01} in the special case $q=0$, and in \cite{FLT21} for general $q$. Setting $X=Y$ gives the limiting scaled density. From
\cite[Eqns.~(7.168) and (7.125) both with $\rho = 1/\pi$]{Fo10}
\begin{equation}\label{4.15}
\mathcal R_{1,0,\beta=1}(X) |_{\substack{p \mapsto p-1 \\ q=0}}
= \mathcal R_{1,0,\beta=2}(X) |_{ q=0}
+ p {J_{p-1/2}( X) \over 2 X^{1/2} }
\int_X^{ \infty} s^{-1/2}	J_{p+1/2}( s) \, ds
\end{equation}
and
\begin{equation}\label{4.16}
\mathcal R_{1,0,\beta=4}(X/2) |_{\substack{p \mapsto p/2 \\ q=0}}
= \mathcal R_{1,0,\beta=2}(X) |_{ q=0}
- p {J_{p-1/2}( X) \over 2 X^{1/2} }
\int_0^{ X} s^{-1/2}	J_{p+1/2}( s) \, ds, 
\end{equation}
where in obtaining the first of these use has been made of the fact that
$$
\int_0^\infty s^{-1/2} J_{p+1/2}(s) \, ds =
2^{-1/2} {\Gamma((p+1)/2) \over \Gamma(p/2+1)}.
$$

For general $(p,q)$, a unified treatment of $\beta = 1,4$ is possible through the parameter transformation
\begin{equation}\label{eq:functional:beta14:parameters}
(p,q)\mapsto
\begin{cases}
(a-1,Q/2),&\beta=1,\quad a>0,\\
(a/2,Q),&\beta=4,\quad a>-1/2,
\end{cases}
\qquad Q\in\mathbb R.
\end{equation}
Also, as a modification of \eqref{fg},
for $a>-1/2$ introduce the functions \begin{align}\label{eq:functional:beta14:real:pair}
\psi(X)
=\frac{X^{a+1}e^{-iX}}{2^{a+1/2}\Gamma(a+3/2)}
{}_1F_1(a+1+iQ;2a+2;2iX),\quad
\phi(X)=\psi'(X)+\frac aX\psi(X).
\end{align}
Kummer's equation gives
\begin{equation}\label{eq:functional:beta14:real:ode}
\psi''(X)+
\left(1+\frac{2Q}{X}-\frac{a(a+1)}{X^2}\right)\psi(X)=0,
\end{equation}
and hence
\begin{equation}\label{eq:functional:beta14:real:system}
\phi'(X)=\frac aX\phi(X)-\left(1+\frac{2Q}{X}\right)\psi(X),
\qquad
\psi'(X)=\phi(X)-\frac aX\psi(X).
\end{equation}
Generalising the integral in \eqref{4.15} and \eqref{4.16}, introduce
\begin{align}\label{4.21}
\mathcal J_{a,Q,\beta}(X)=
\begin{cases}
\displaystyle \int_X^\infty \frac{\psi(t)}t\,dt,&\beta=1,\\[6pt]
\displaystyle-\int_0^X\frac{\psi(t)}t\,dt,&\beta=4.
\end{cases}
\end{align}
These functions can be used to generalise
\eqref{4.A5} to the case $q\ne 0$, and moreover to extend this basis to a further two functions which turns out is required for application to $\beta = 1,4$.
Specifically, we define
\begin{align}\label{eq:functional:beta14:basis}
&v_1^{a,Q}(X)=\phi(X)^2, \quad 
v_2^{a,Q}(X)=\psi(X)^2,\quad
v_3^{a,Q}(X)=\frac{\phi(X)\psi(X)}X,\nonumber\\
&v_4^{a,Q,\beta}(X)=\frac{\phi(X)\mathcal J_{a,Q,\beta}(X)}X,\quad
v_5^{a,Q,\beta}(X)=\psi(X)\mathcal J_{a,Q,\beta}(X).
\end{align}
We remark that in the case $Q=0$, the first three of these are given in terms of Bessel functions according to \eqref{4.A5}.
Similarly
\[
v_4^{a,Q=0,\beta}(X) = {J_{a-1/2}(X) \over \sqrt{X}}
\begin{cases}  \int_X^\infty s^{-1/2} J_{a+1/2}(s) \, ds, \: \: (\beta = 1), \\[1mm]
-\int_0^X s^{-1/2} J_{a+1/2}(s) \, ds, \: \: (\beta = 4),
\end{cases}
\]
\[
v_5^{a,Q=0,\beta}(X) = \sqrt{X} J_{a+1/2}(X) 
\begin{cases} \int_X^\infty s^{-1/2} J_{a+1/2}(s) \, ds, \: \: (\beta = 1), \\[1mm]
-\int_0^X s^{-1/2} J_{a+1/2}(s) \, ds, \: \: (\beta = 4).
\end{cases}
\]

\begin{proposition}\label{prop:functional:beta14:leading:q}
The limiting scaled densities can be written in terms of 
the basis in \eqref{eq:functional:beta14:basis} according to
\begin{equation}\label{eq:functional:beta14:leading:q}
\begin{aligned}
&\begin{cases}
\left.\mathcal R_{1,0,1}(X)\right|_{p=a-1,\,q=Q/2},&\beta=1,\\[2pt]
\left.\mathcal R_{1,0,4}(X/2)\right|_{p=a/2,\,q=Q},&\beta=4
\end{cases}\\
&\quad=A_{a,Q}\left[
v_1^{a,Q}(X)+\left(1+\frac{2Q}X\right)v_2^{a,Q}(X)-2av_3^{a,Q}(X)
+av_4^{a,Q,\beta}(X)-\frac QXv_5^{a,Q,\beta}(X)\right],
\end{aligned}
\end{equation}
where 
\begin{equation}\label{eq:functional:beta14:normalization:q}
A_{a,Q}=\frac{e^{\pi Q}|\Gamma(a+1+iQ)|^2}{2\Gamma(a+1)^2}.
\end{equation}
\end{proposition}

\begin{proof}
The spectrum singularity scaled limit of the general $(p,q)$ analogue of the top right entry in the matrix kernels 
\eqref{K14} has been specified in
\cite[Eq.~(3.24)]{FLT21} ($\beta = 1$) and
\cite[Eq.~(3.29) corrected by the removal of the factor of $1/2$]{FLT21} ($\beta = 4$). The structure is that of the $\beta =2$
correlation kernel (with $X,Y \mapsto 2X, 2Y$ in the case $\beta = 4$), plus a rank one term in which the dependence on $X$ and $Y$ factorises. The density is obtained by taking the limit $Y \to X$. The $\beta = 2$ term is then given by \eqref{4.10}.
Recalling the notation \eqref{fg} and
denoting $c=2^{a+1/2}\Gamma(a+3/2)$, the contiguous identities give
\[
X^ae^{-iX}f_{a,Q}(X)=\frac c{2a+1}(\phi(X)+i\psi(X)),
\qquad
X^ae^{-iX}g_{a,Q}(X)=\frac cX\psi(X).
\]
Substituting these into the limit form gives $A_{a,Q}(\phi(X)\psi'(X)-\phi'(X)\psi(X))$.

The rank-one terms from the expressions
in \cite[Appendix~A.3]{FLT21} are recognised as
\[
A_{a,Q}\frac{a\phi(X)-Q\psi(X)}{X}\mathcal J_{a,Q,\beta}(X),
\]
with $\mathcal J_{a,Q,\beta}(X)$ in the case $\beta =4$ written in the form
\[
  \int_X^\infty \frac{\psi(t)}t\,dt-B_{a,Q},
\quad
B_{a,Q}=\int_0^\infty\frac{\psi(t)}t\,dt=
\frac{\sqrt\pi\,\Gamma(a+1)e^{-\pi Q/2}}
{2^{a+1/2}|\Gamma((a+2+iQ)/2)|^2}.
\]
The value of $B_{a,Q}$ follows from the whole-line polynomial integral in \cite[Appendix~A.2]{FLT21}. Subtracting it from the tail integral gives $-\int_0^X\psi(t)\,dt/t$, as in \eqref{4.21}.
\end{proof}

Using \eqref{eq:functional:beta14:real:system} and $\mathcal J_{a,Q,\beta}'(X)=-\psi(X)/X$, we get the following generalisation of Proposition \ref{P4.1}.

\begin{proposition}\label{P4.1v}
    We have
\begin{align}\label{4.A6v}
&\mathcal D_X v_1^{a,Q}(X) = (1 + 2a) v_1^{a,Q}(X) - 2X(X+2Q) v_3^{a,Q}(X), \nonumber \\
& \mathcal D_X v_2^{a,Q}(X) = (1 - 2a) v_2^{a,Q}(X) + 2 X^2 v_3^{a,Q}(X), 
\nonumber \\
&\mathcal D_X v_3^{a,Q}(X) = v_1^{a,Q}(X) - \Big ( 1 + {2 Q \over X} \Big ) v_2^{a,Q}(X), \nonumber \\
&\mathcal D_X v_4^{a,Q,\beta}(X) = a v_4^{a,Q,\beta}(X) - \Big ( 1 + {2 Q \over X} \Big ) v_5^{a,Q,\beta}(X)-v_3^{a,Q}(X), \nonumber \\
& \mathcal D_X v_5^{a,Q,\beta}(X) = 
X^2 v_4^{a,Q,\beta}(X) + (1 - a) v_5^{a,Q,\beta}(X) - v_2^{a,Q}(X). 
\end{align}
    \end{proposition}

We can use these relations in turn to deduce the evaluation of
the first density correction as specified by a differential relation in Theorem
\ref{thm:hg:density:correction} for
$\beta = 1,4$

    \begin{corollary}\label{Cor1}
    We have 
    \begin{align}\label{4.29}
&\begin{cases}
\displaystyle\frac{1}{A_{a,Q}}\left.\mathcal R_{1,1,1}(X)\right|_{p=a-1,\,q=Q/2},&\beta=1,\\[5pt]
\displaystyle\frac{4}{A_{a,Q}}\left.\mathcal R_{1,1,4}(X/2)\right|_{p=a/2,\,q=Q},&\beta=4
\end{cases}\nonumber\\
& \quad = \left[ -\frac{a^2}{6} - \frac{QX}{3} \right] v^{a,Q}_1(X) 
+ \left[ -\frac{3Q^2 + a^2 - a}{6} - \frac{QX}{3} - \frac{Q(a^2 - 1)}{6X} \right] v^{a,Q}_2(X)  \nonumber \\
 & \qquad + \left[ \frac{a^3 - a}{6} + \frac{Q(3a + 1)X}{6} \right] v^{a,Q}_3(X) 
+ \left[ \frac{a^2 - a^4}{6} + \frac{(Q^2 + a)X^2}{6} \right] v^{a,Q,\beta}_4(X)  \nonumber \\
 & \qquad + \left[ \frac{(a - 1)(Q^2 + a^2)}{6} + \frac{Q(a - 1)X}{6} + \frac{Qa(a^2 - 1)}{6X} \right] v^{a,Q,\beta}_5(X).
\end{align}
\end{corollary}

\begin{proof}
This follows from a direct calculation, making use too of the fact that the differential operator in \eqref{eq:hg:density:correction} with $\beta =1, p = a-1, q=Q/2$ is equal to four times the differential operator with
$\beta =4, p =a/2, q=Q$ and $x \mapsto x/2$.
\end{proof}


\begin{remark} ${}$ \\
1.~In the case $\beta =1$, being reliant on the differential 
relation \eqref{eq:hg:density:correction}, the result of Corollary \ref{Cor1} is conditional on the validity of the latter, which while requiring $\beta$ even in the proof one would expect to hold for all $\beta > 0$. \\
2.~One sees that for $Q=0$, the expression \eqref{4.29} is
a linear combination of the basis \eqref{eq:functional:beta14:basis} with scalar coefficients, each of which vanishes for $a=0$. Both properties are analogous to the corresponding result for $\beta =2$
\eqref{4.C5a}. \\
3.~As stated in the corresponding proof, the calculation underpinning \eqref{eq:functional:beta14:leading:q} 
was carried out in \cite{FLT21} by taking the scaling limit of the finite $N$ correlation kernel. Extending that calculation to the first two orders (by the use of the expansion variable $M$, the first order term vanishes) would be an alternative way to derive
\eqref{4.29}. Such a first principles calculation has been undertaken at the $\beta=1$ hard edge scaling of the Laguerre ensemble \cite[Appendix E]{FRS26}, and of
the $\beta = 1$ and 4 hard edge of the Jacobi ensemble
\cite{FRS26a}. In those cases a differential relation analogous
to \eqref{eq:hg:density:correction} was not known at the time.

\end{remark}


\providecommand{\bysame}{\leavevmode\hbox to3em{\hrulefill}\thinspace}
\providecommand{\MR}{\relax\ifhmode\unskip\space\fi MR }
\providecommand{\MRhref}[2]{%
  \href{http://www.ams.org/mathscinet-getitem?mr=#1}{#2}
}
\providecommand{\href}[2]{#2}


\renewcommand{\thesection}{A} 
\renewcommand{\theHsection}{A} 
\setcounter{equation}{0}
\setcounter{theorem}{0}

\section*{Appendix A: Scaled large $N$ expansion of $\rho_{(1),N}^{(2 \tilde{p}/\beta,0)}(\theta)$ for general $\beta > 0$}

From its definition,
\begin{multline}\label{A.1}
\rho_{(1),N}^{(2 \tilde{p}/\beta,0)}(\theta) 
 =
{N \over Z_N |_{p=2 \tilde{p}/\beta, q=0}} \\
\times
|1 - e^{i \theta} |^{2 \tilde{p}}
\int_0^{2 \pi} d \theta_2 \cdots \int_0^{2 \pi} d \theta_N \, \prod_{l=2}^N |1 - e^{i \theta_l} |^{2 \tilde{p}} |  
e^{i \theta}- e^{i \theta_l} |^\beta
\prod_{2 \le j < k \le N} |e^{i \theta_k} -
e^{i \theta_j} |^\beta.
\end{multline}
Rotational invariance of the integrand allows for each $\theta_l$ to be replaced by $\theta_l + \theta$. Doing this, the factors in the product over $l$ read
$|1 - e^{i ( \theta + \theta_l)} |^{2 \tilde{p}} |  
1 - e^{i \theta_l} |^\beta$. With $\tilde{p}$ a positive integer, upon writing
$$
|1 - e^{i ( \theta + \theta_l)} |^{2 \tilde{p}} =
(1 - e^{i ( \theta + \theta_l)} )^{ \tilde{p}}
(1 - e^{-i ( \theta + \theta_l)} )^{ \tilde{p}},
$$
we see that in this case the multiple integral in
\eqref{A.1},
$I_{N,\tilde{p}}(z)$ say with $z = e^{i \theta}$,
is a Laurent polynomial in 
$z$ of positive and negative degree $\tilde{p}(N-1)$. Specifically
\begin{multline}\label{IN}
I_{N,\tilde{p}}(z) = z^{-\tilde{p} (N-1)} \\
\times \int_0^{2 \pi} d \theta_2 \cdots \int_0^{2 \pi} d \theta_N \, \prod_{l=2}^N 
e^{i \tilde{p} (\pi - \theta_l)}
(1 - z e^{i  \theta_l} )^{2 \tilde{p}}
| 1 - e^{i \theta_l} |^\beta
\prod_{2 \le j < k \le N} |e^{i \theta_k} -
e^{i \theta_j} |^\beta.
\end{multline}
This multiple integral belongs to the class that admits an evaluation in terms of a Jack polynomial
based hypergeometric function with $2 \tilde{p}$ arguments, all set equal.

\begin{proposition}\label{A1p}
With $z = e^{i \theta}$
we have
\begin{equation}\label{INa}
\rho_{(1),N}^{(2 \tilde{p}/\beta,0)}(\theta) 
 = K_{N,\tilde{p},\beta} | 1 - z |^{2\tilde{p} } z^{-\tilde{p} (N-1)}
 \prescript{}{2}{F}_1^{(\beta/2)}\Big (
 -N + 1, 1  + 2 \tilde{p}/\beta; 2 + 4 \tilde{p}/ {\beta};
 (1 - z)^{[2 \tilde{p}]} \Big ),
 \end{equation}
where
\begin{equation}\label{INb}
K_{N,\tilde{p},\beta} = {N \over 2 \pi}  {
{\sf M}_{N-1}(\tilde{p}+\beta/2, \tilde{p}+\beta/2;\beta/2)
\over
{\sf M}_N(\tilde{p}, \tilde{p};\beta/2) 
 }.
 \end{equation}
\end{proposition}

\begin{proof}
With $z=1$, the function $\prescript{}{2}{F}_1^{(\beta/2)}$
in \eqref{INa} 
evaluates to unity. We can check that \eqref{INa} at this
point is consistent with \eqref{A.1} and the  definition of the Morris integral \eqref{eq:hg:morris}. We now establish the dependence on $z$. From \cite[Eq.~(13.6)]{Fo10} we have that the multiple integral in \eqref{IN} is proportional to
\begin{equation}\label{INc}
\prescript{}{2}{F}_1^{(\beta/2)}\Big (
 -N + 1, 1  + 2 \tilde{p}/\beta; -N +1 + 2 (\tilde{p}-1)/\beta;
 z^{[2 \tilde{p}]} \Big ).
  \end{equation}
Now using the transformation identity of \cite[Prop.~13.1.7]{Fo10}
establishes the $z$ dependence as specified in \eqref{INa},
thus completing the derivation.
\end{proof}

\begin{remark} ${}$ \\
1.~In the case $\beta$ even and $\tilde{p} = \beta/2$, the result \eqref{INa} reduces to the case $k=1$,
$(p,q) = (1,0)$, of \eqref{eq:hg:finite:correlation}. \\
2.~The evaluation of a multiple integral more general than that in \eqref{A.1} can be found in
\cite[Prop.~3.7]{Fo24}.
\end{remark}

The working of \S \ref{S3.1} can be repeated starting with the result of Proposition \ref{A1p} to give the same conclusion as that of Theorem \ref{thm:hg:even:expansion} for $k=1$, now valid for general $\beta > 0$, although with the restriction $(p,q) = (2 \tilde{p}/\beta,0)$ with
$\tilde{p}$ a positive integer. Thus, for these parameters,
$(2 \pi /M) \rho_{(1),N}^{(2 \tilde{p}/\beta,0)}(2 \pi X/M)$ with
$M = N + 2\tilde{p}/\beta $ has an asymptotic expansion in powers of $M^{-2}$. To be more explicit, with
$\mathcal R_{1,N}(x) = (2/M) \rho_{(1),N}^{(2 \tilde{p}/\beta,0)}(2 x/M)$, we have that 
 the expansion \eqref{eq:hg:even:expansion} with $k=1$ again
 holds. For the leading term, analogous to \eqref{eq:hg:leading:density}
we calculate
\begin{equation}\label{INd}
\mathcal R_{1,0,\beta}(x) 
\Big |_{\substack{p = 2 \tilde{p}/\beta \\  q=0}}   =
\mathcal A_{\beta,p,q}
\Big |_{\substack{ p = 2 \tilde{p}/\beta \\ q = 0}} \,
x^{2 \tilde{p}} 
e^{ 2 i\tilde{p} x}
\prescript{}{1}{F}_1^{(\beta/2)}(1+ 2 \tilde{p}/\beta ;2 + 4 \tilde{p}/\beta;(-2ix)^{[2 \tilde{p}]})
\end{equation}
(here we have taken the complex conjugate of the final answer for
convenience).
For $\beta$ even,
this must agree with setting $p = 2 \tilde{p}/\beta$ in \eqref{eq:hg:leading:density}, implying in particular the identity
\begin{equation}\label{INe}
e^{ 2 i\tilde{p} x}
\prescript{}{1}{F}_1^{(\beta/2)}(1+ 2 \tilde{p}/\beta ;2 + 4 \tilde{p}/\beta;(-2ix)^{[2 \tilde{p}]}) = 
e^{i\beta x}
\prescript{}{1}{F}_1^{(\beta/2)}(1+ 2 \tilde{p}/\beta ;2 + 4 \tilde{p}/\beta;(-2ix)^{[\beta]}),
\end{equation}
valid for $\beta$ even and $\tilde{p}$ a positive integer.

In the case $\tilde{p}=1$ more explicit formulas are possible.
The first of these comes about from a conjectured evaluation of the integral in \eqref{IN} in terms of the classical
${}_2F_1$ function \cite{Fo92j}. In \cite[Eq.~(4.21) with $\eta = 1/\pi$]{Fo92} it was shown
to imply 
\begin{multline}\label{INf}
\mathcal R_{1,0,\beta}(x) \Big |_{\substack{ \tilde{p} = 1 \\ q = 0} } = {1 \over \pi}  \\ \times \bigg ( 1 - 
{4 \over \beta x^{4/\beta}} \Big (
\cos(2x) \int_0^x s^{-1+4/\beta} \cos(2 s) \, ds +
\sin(2x) \int_0^x s^{-1+4/\beta} \sin(2 s) \, ds \Big ) \bigg ).
\end{multline}
The integrals can be evaluated for $\beta = 2$, showing
$\pi \mathcal R_{1,0,\beta}(\pi x)$ as given by this formula reduces to the
functional form in \eqref{2.4a1}, as is consistent with
\eqref{eq:hg:unit:scaling} with $k=1$. On the other hand, from an approach based on a stochastic differential equation
viewpoint of the circular $\beta$ ensemble \cite{LV22}, it is established in \cite[Eq.~(109) with $\lambda = 2x$, and multiplication by 2 to match our normalisation]{QV25} that 
\begin{equation}\label{INg}
\mathcal R_{1,0,\beta}(x) \Big |_{\substack{ \tilde{p} = 1 \\ q = 0} }=  {1 \over \pi}
\sum_{k=1}^\infty {(-1)^{k-1} (2x)^{2k} \over (1+4/\beta)_{2k}}.
\end{equation}
Indeed this can be verified to be 
the power series form of \eqref{INf}.

\end{document}